%% file: main.tex
\documentclass{article}

\usepackage{microtype}
\usepackage{graphicx}
\usepackage{booktabs}
\usepackage{tabularx,array}
\usepackage{amsmath,amssymb,mathtools,amsthm,bm}
\usepackage[table]{xcolor}
\usepackage{hyperref}
\usepackage[preprint]{icml2027}
\hypersetup{pdfsubject={Preprint}}
\usepackage[capitalize,noabbrev]{cleveref}
\usepackage{multirow}
\usepackage{placeins}
\usepackage{tcolorbox}
\definecolor{TAblue}{RGB}{204,236,204} 
\newtheorem{theorem}{Theorem}[section]
\newtheorem{proposition}[theorem]{Proposition}

\theoremstyle{definition}

\theoremstyle{remark}

\icmltitlerunning{Tangent-Actor for High-Dimensional Semilinear PDEs}

\begin{document}
\twocolumn[
\icmltitle{Tangent-Actor: Learning to Linearize High-Dimensional Semilinear PDEs}

\begin{icmlauthorlist}
\icmlauthor{Yeping Wang}{gatech}
\icmlauthor{Jiecheng Lu}{gatech}
\icmlauthor{Yunhui Jiang}{gatech}
\icmlauthor{Peng Qiu}{gatech}
\icmlauthor{Shihao Yang}{gatech}
\end{icmlauthorlist}

\icmlaffiliation{gatech}{
H. Milton Stewart School of Industrial and Systems Engineering,
Georgia Institute of Technology,
Atlanta, GA, USA
}

% Add your actual email if you are the corresponding author:
\icmlcorrespondingauthor{Yeping Wang}{ywang4280@gatech.edu}

\icmlkeywords{high-dimensional PDEs, Feynman--Kac,
policy iteration, variance reduction}
\vskip 0.3in
]

\printAffiliationsAndNotice{}

\begin{abstract}
Nonlinear use of noisy Monte Carlo estimates can amplify error
in high-dimensional semilinear PDE solvers, especially when the
driver depends on a gradient.
We introduce \emph{Tangent-Actor} (TA) method, which learns state-dependent
tangents of the driver and evaluates each resulting linear PDE
via Feynman--Kac sampling. TA uses the resulting value and
pathwise gradient estimates to refine the actor and reuses
the learned gradient field to construct a martingale control
variate.
Under smoothness and stability assumptions, actor consistency
gives a quadratic solution-error bound, exact actor updates yield
ordered bounds for jointly convex or concave drivers. 
In fixed-configuration experiments across dimensions 20--400,
TA achieves the lowest RMSE among the evaluated baselines
in 39 of 40 whole-function settings and all 20 single-point
settings.
\end{abstract}

\input{sections/introduction}
\input{sections/problem}

\input{sections/method}

\input{sections/experiments}
\input{sections/limitations}
\input{sections/conclusion}
\FloatBarrier
\bibliography{references}
\bibliographystyle{icml2027}

\clearpage
\appendix

\twocolumn[{
    \begin{center}
        {\Huge\bfseries Appendix}
    \end{center}
    \vspace{1em}
}]

\input{appendix/examples}

\input{appendix/table}
\FloatBarrier
\input{appendix/proofs}
\input{appendix/graph}
\FloatBarrier
\input{appendix/experimental_configurations}
\end{document}

%% file: sections/introduction.tex
\section{Introduction}

\begin{figure}[ht]
    \centering
    \includegraphics[width=0.5\textwidth]
    {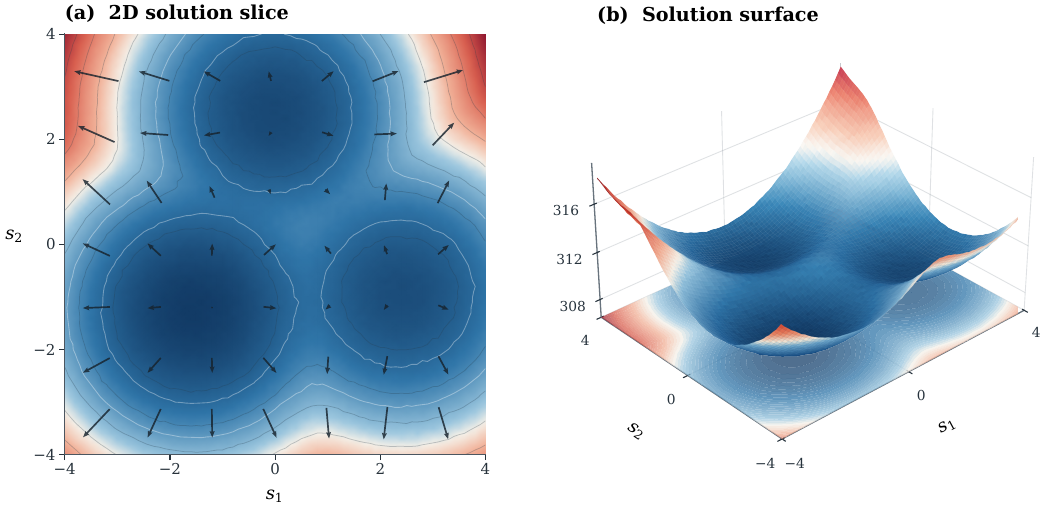}
    \caption{
    \textbf{An Example Solution by
    Tangent-Actor.}
    }
    \label{fig:intro_solution}
\end{figure}

High-dimensional semilinear parabolic partial differential equations
(PDEs) arise in stochastic control, financial mathematics, and
systems evolving under uncertainty
\citep{fleming2006controlled,pham2009continuous}.
Even a two-dimensional slice of a high-dimensional solution can have
nontrivial structure (Figure~\ref{fig:intro_solution}).
Traditional numerical methods, including finite difference,
finite volume, and finite element methods
\citep{leveque2007finite,eymard2000finite,brenner2008mathematical},
often suffer from the curse of dimensionality.
Multilevel Picard (MLP) methods offer a remarkable alternative:
by combining Picard iteration with Monte Carlo sampling,
they solve high-dimensional PDEs without constructing spatial
grids and provide rigorous polynomial-complexity guarantees
for important classes of semilinear equations
\citep{hutzenthaler2020mlp,hutzenthaler2020gradient}.

Yet full-history MLP can still suffer from the curse of
dimensionality: \citet{hutzenthaler2025curse} give a PDE whose
exact solution depends on one coordinate but whose stochastic
approximation deteriorates as the ambient dimension grows.
One possible source of error is nonlinear use of noisy gradient
estimates. For a quadratic gradient-dependent driver $f(z)=\|z\|^2$,
let an unbiased Monte Carlo gradient estimate be
$\hat{z}=z+\varepsilon$, with $\mathbb{E}[\varepsilon]=0$. Then
\[
\mathbb{E}[ \|\hat z\|^2]
=
\|z\|^2+\mathbb{E}[ \|\varepsilon\|^2].
\]

\begin{figure}[t]
  \centering
  \includegraphics[width=0.5\textwidth]
  {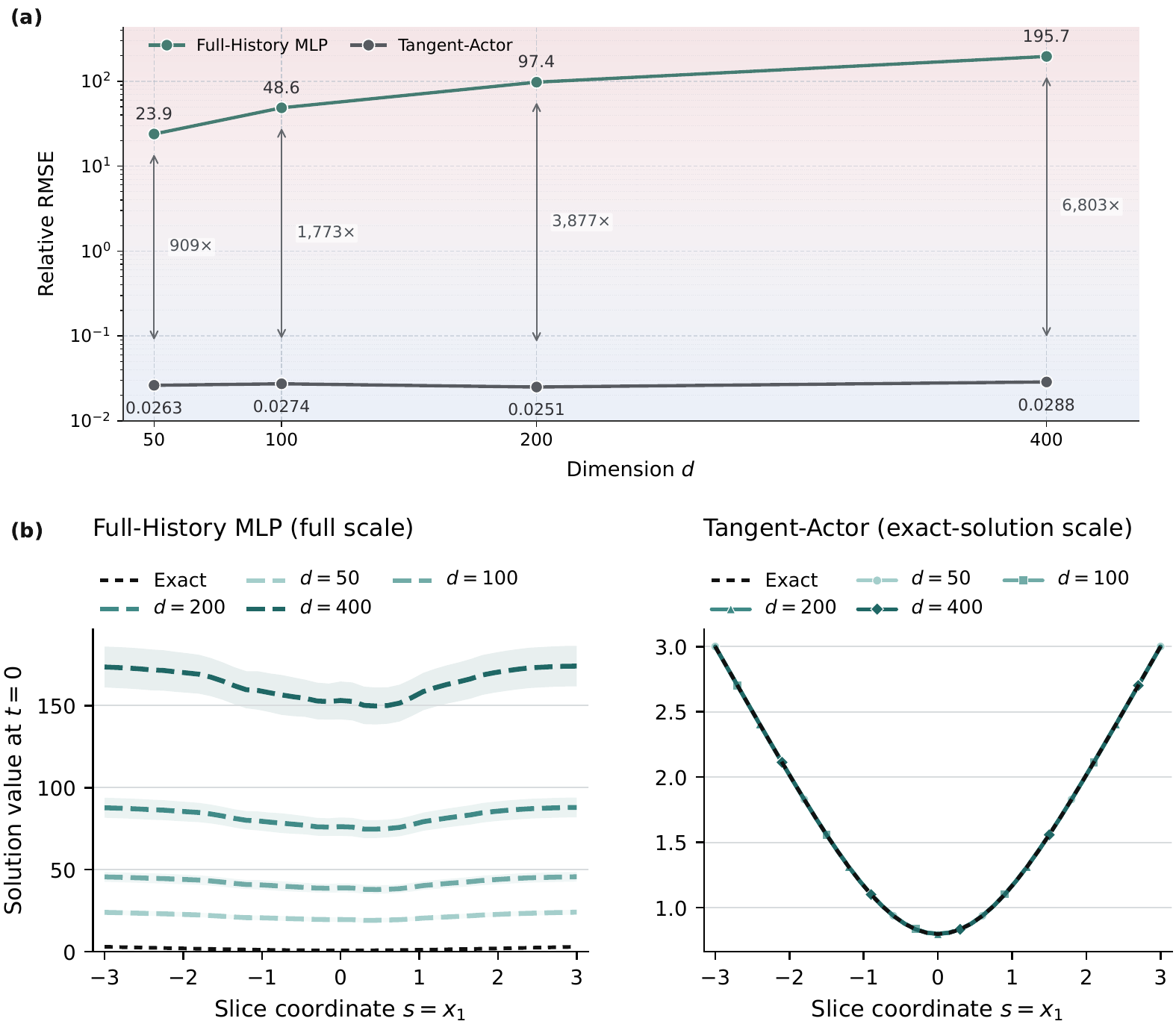}
  \caption{
  \textbf{Dimension scaling on the MLP counterexample.}
  (a) At a fixed Full-History MLP budget, relative RMSE grows
  rapidly with ambient dimension, whereas Tangent-Actor remains
  accurate.
  (b) One-dimensional slices at $t=0$ and
  $x=(s,0,\ldots,0)$ show that the Full-History MLP solution
  develops a dimension-dependent upward error, while
  Tangent-Actor remains aligned with the exact solution.
  }
  \label{fig:mlp_failure_scaling}
\end{figure}

The covariance contribution can grow with dimension and persists
when outer evaluations are averaged at a fixed inner sampling budget.
Recursive evaluation can propagate this bias alongside ordinary
sampling variance. This calculation illustrates a possible mechanism;
Figure~\ref{fig:mlp_failure_scaling} shows dimensional instability
on this example: the RMSE of the evaluated full-history MLP estimator is
$909\times$ that of Tangent-Actor at $d=50$, increasing to
$6{,}803\times$ at $d=400$. 
Appendix~\ref{app:mlp_budget} shows that this
growth persists across larger recursion depths and sampling budgets
(Table~\ref{tab:hn_fhmlp_budget_depth_sweep}).

\begin{figure*}[t]
    \centering
    \includegraphics[width=\textwidth,height=7cm]{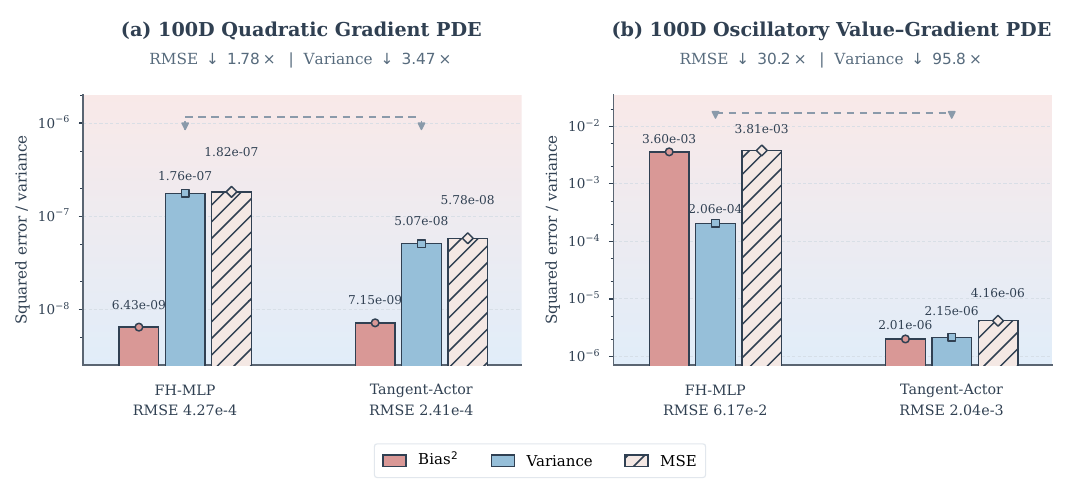}
    \caption{\textbf{Bias--variance decomposition on two 100D PDEs.}
Compared with FH-MLP, Tangent-Actor reduces the estimation
variance on both PDEs and substantially reduces the bias
on the oscillatory value--gradient PDE.}
    \label{fig:bias_variance}
\end{figure*}
Tangent-Actor learns state-dependent affine tangents of the
nonlinear driver, transforming the original nonlinear PDE
into a sequence of linear PDEs. Each linear PDE is solved
via a nonrecursive Feynman--Kac expectation, and its solution
is used to refine the actor. Its gradient output also serves as a martingale
control variate, without another network.
Figure~\ref{fig:bias_variance} separates the two effects.
When the two methods have comparable bias,
as in the quadratic-gradient PDE, Tangent-Actor
produces a substantially lower-variance estimator.
When FH-MLP exhibits much larger bias, as in the
oscillatory value--gradient PDE, Tangent-Actor
achieves both lower bias and lower variance.

\subsection{Our Contributions}

Our contributions are threefold:

(1) \textbf{Neural PDE solver.}
We explain how nonlinear evaluation of noisy Monte Carlo
gradient estimates can introduce dimension-dependent bias,
shedding light on a documented failure mode of full-history MLP.
Motivated by this observation, we introduce \emph{Tangent-Actor}.
Our method unifies learned linearization and martingale
variance reduction in a terminal-aware neural solver,
without requiring ground-truth PDE solution labels.

(2) \textbf{Theoretical analysis.}
We derive exact identities for the linearization
error and residual Monte Carlo variance, establish
conditional second-order error bounds in the
tangent defect, and characterize ideal actor
improvement for convex or concave drivers.

(3) \textbf{Empirical evaluation.}
We demonstrate strong accuracy across high-dimensional
semilinear PDEs, including HJB, Allen--Cahn, and
coupled nonlinear equations.
Comparisons with Deep Picard and PINN-based baselines,
together with a known FH-MLP failure example,
validate the effectiveness of learned linearization
across diverse nonlinearities and dimensions.

\section{Related Work}
\label{sec:related_work}

\textbf{Multilevel Picard and stochastic fixed-point methods.}
Multilevel Picard (MLP) methods combine stochastic representations, Picard iteration, and multilevel Monte Carlo to solve high-dimensional semilinear PDEs without spatial grids, with rigorous complexity guarantees under suitable assumptions \citep{e2021multilevel,hutzenthaler2020gradient}. However, nonlinear recursive evaluations can propagate sampling errors, and a recent counterexample establishes that full-history MLP can still suffer from the curse of dimensionality \citep{hutzenthaler2025curse}. Alternative approaches to unbiased estimation include branching diffusions for polynomial nonlinearities \citep{henrylabordere2019branching} and randomized debiasing techniques \citep{rhee2015unbiased,blanchet2015unbiased}. Deep Picard Iteration (DPI) \citep{han2026dpi} instead uses neural regression on solution values and gradients, with control variates for gradient estimation. Tangent-Actor learns linearizations of the nonlinear driver, allowing each iteration to be evaluated through a linear Feynman--Kac representation.

\textbf{Neural solvers for high-dimensional PDEs.}
Regression-based Monte Carlo methods have long been used to solve backward stochastic differential equations (BSDEs) \citep{gobet2005regression}. Deep BSDE trains neural networks to match terminal conditions along simulated trajectories \citep{han2018deepbsde}, whereas deep backward dynamic programming \citep{hure2020deepbackward} and deep splitting \citep{beck2021splitting} solve backward sequences of local regressions with one network per time step; regression errors propagate through this induction \citep{germain2022approximation}, and refining the time grid requires retraining the whole chain. Physics-informed neural networks (PINNs) approximate solutions by minimizing PDE residuals \citep{raissi2019pinn}. For high-dimensional PDEs, Hutchinson trace estimation (HTE) reduces the cost of second-order derivatives \citep{hu2024hte}, while stochastic dimension gradient descent (SDGD) samples derivative coordinates \citep{hu2024sdgd}. Tangent-Actor instead linearizes the driver around a learned actor over the whole horizon, so its nonlinear residual is second order in the actor mismatch rather than tied to a step size, and stochastic solutions of the linearized PDEs supply supervised targets.

\textbf{Policy iteration and neural linearization.}
Successive linearization has a long history in quasilinearization and Newton-type methods \citep{bellman1965quasilinearization}, as well as policy iteration \citep{bokanowski2009howard,ito2021policy}. Neural policy iteration has also been developed for optimal control, including PINN-based evaluation of linear PDEs \citep{meng2024policy}, value-gradient learning \citep{bensoussan2023valuegradient}, and actor--critic methods \citep{cohen2025actorcritic}. Our approach learns tangent approximations of the general semilinear driver $f(u,z)$, without requiring a physical control interpretation. Each linearized PDE is evaluated through weighted Feynman--Kac expectations, whose values and gradients supervise the next actor. For convex or concave drivers, this construction also connects actor approximation error to PDE solution error.

\textbf{Martingale control variates.}
Martingale-based variance reduction is well established in stochastic PDE solvers. Learned solution gradients have been used as control variates for linear Feynman--Kac estimators \citep{sabate2022unbiased}, with related SDE-based approaches analyzed in \citet{richter2022robust}. DPI also employs control variates for gradient estimation \citep{han2026dpi}. Tangent-Actor reuses the learned actor itself as the martingale integrand for each linearized PDE. Differentiating the corrected Feynman--Kac sample supplies value and gradient labels without a separate network; the variance identity applies to the value estimate, not necessarily to gradient labels.

\begin{figure*}[t]
    \centering
    \includegraphics[width=0.95\textwidth]{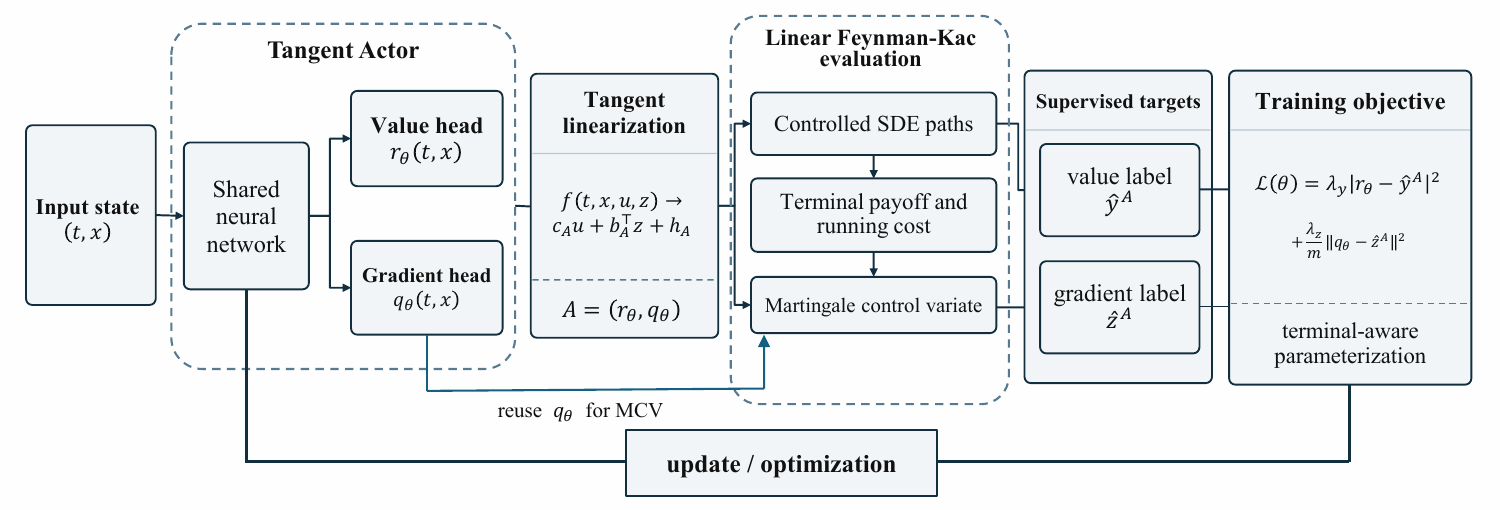}
    \caption{\textbf{One actor-refinement iteration of Tangent-Actor.}
The frozen actor defines a linear PDE, whose Feynman--Kac
evaluation generates value and pathwise gradient labels for
supervise learning. The gradient head is also reused as a
martingale control variate for variance reduction.}
    \label{fig:tangent_actor}
\end{figure*}

%% file: sections/problem.tex
\definecolor{TAAlgoFrame}{RGB}{233, 186, 144}
\tcbset{taalgo/.style={
  colframe=TAAlgoFrame,colback=white,
  boxrule=1.1pt,arc=1.5pt,
  boxsep=0pt,left=5pt,right=5pt,top=4pt,bottom=4pt,
  before skip=1pt,after skip=1pt
}}
\floatstyle{plaintop}
\restylefloat{algorithm}
\section{Tangent-Actor Method}
\label{sec:method}

Given a semilinear PDE, Tangent-Actor learns a value--gradient
actor, solves the linear PDE defined by its tangent, and fits the
next actor to that solution. The selected actor then answers new
queries through fresh stochastic evaluations, without retraining.
Figure~\ref{fig:tangent_actor} shows one update;
Algorithms~\ref{alg:tangent_actor_train}
and~\ref{alg:tangent_actor_infer} give the full procedures.

\subsection{Learning a Tangent-Linear PDE}

Consider a high-dimensional semilinear parabolic PDE
\begin{equation}
\label{eq:problem}
\begin{gathered}
\partial_t u+\mathcal{L}u+f(t,x,u,z_u)=0,\\
z_u=\sigma^\top\nabla u,\qquad u(T,x)=g(x),
\end{gathered}
\end{equation}
where $x\in\mathbb R^d$ and
$\mathcal{L}u=\mu^\top\nabla u+
\frac12\operatorname{Tr}(\sigma\sigma^\top\nabla^2u)$.
The difficulty is that the driver $f$ depends on the
unknown value--gradient pair $(u,z_u)$. Rather than
repeatedly evaluate this nonlinearity on noisy estimates,
we learn \emph{where} to linearize it.

At each state $(t,x)$, a single neural network parameterizes the
actor $A_\theta(t,x)=(r_\theta,q_\theta)$, which specifies the
point at which we linearize the driver in its value and gradient
arguments. We enforce the terminal data exactly by setting
$r_\theta=g+(T-t)R_\theta$ and $q_\theta=z_g+(T-t)Q_\theta$,
where $z_g(x)=\sigma(T,x)^\top\nabla g(x)$. In this paper,
the network is fully connected, has four hidden layers of width 384
with SiLU activations, and outputs the scalar $R_\theta(t,x)$
and the vector $Q_\theta(t,x)\in\mathbb{R}^m$.

Let $u$ denote the solution of the original nonlinear PDE
\eqref{eq:problem}. For a fixed actor $A=(r,q)$, we replace the
driver by its affine tangent at $(r,q)$ and denote the solution
of the resulting linear PDE by $v^A$. Writing
$z_{v^A}=\sigma^\top\nabla v^A$, the tangent evaluated at this
value--gradient pair is
\begin{equation}
\label{eq:tangent}
\begin{aligned}
\mathcal T_A(v^A,z_{v^A})
&= f(t,x,r,q) + c_A(v^A-r) + b_A^\top(z_{v^A}-q) \\
&= c_A v^A + b_A^\top z_{v^A} + h_A,
\end{aligned}
\end{equation}
where $c_A$ and $b_A$ are the derivatives of $f$ with respect
to its value and gradient arguments, respectively, evaluated at
$(t,x,r,q)$, and $h_A=f(t,x,r,q)-c_A r-b_A^\top q$.
Since these coefficients are known functions of $(t,x)$, $v^A$
solves the linear PDE
\begin{equation}
\label{eq:linear_pde}
\begin{gathered}
\partial_t v^A+\mathcal L v^A+c_Av^A+b_A^\top z_{v^A}+h_A=0,\\
v^A(T,x)=g(x).
\end{gathered}
\end{equation}

Why update the actor? The tangent agrees with the driver at
$(r,q)$, while the linear PDE evaluates it at $(v^A,z_{v^A})$.
If these pairs coincide at every state, then $v^A$ satisfies
the original PDE with the same terminal data, so $v^A=u$ by
uniqueness. This motivates using $(v^A,z_{v^A})$ as the target
for the next actor, giving a Newton-type update in the exact
case. Section~\ref{sec:theory} bounds the solution error when
the two pairs are close and shows that exact updates tighten
lower bounds on $u$ for jointly convex drivers and upper bounds
for jointly concave drivers.

\subsection{Stochastic Evaluation and Supervision}

The benefit of freezing the actor is that
\eqref{eq:linear_pde} admits a nonrecursive
Feynman--Kac representation. Define the actor-dependent
drift $\mu_A=\mu+\sigma b_A$ and simulate
\begin{equation}
\label{eq:controlled_sde}
dX_s^A=\mu_A(s,X_s^A)\,ds+\sigma(s,X_s^A)\,dW_s,
\end{equation}
starting from $X_t^A=x$. With $C_s^A=\exp(\int_t^s c_A(\ell,X_\ell^A)\,d\ell)$,
each simulated path yields an uncorrected Feynman--Kac
payoff
\begin{equation}
\label{eq:fk}
P^A=C_T^A g(X_T^A)+\int_t^T C_s^A h_A(s,X_s^A)\,ds.
\end{equation}
The solution of the linear PDE is given by
$v^A(t,x)=\mathbb E_{t,x}[P^A]$.
Appendix~\ref{app:mlp_tutorial} illustrates this
Feynman--Kac representation in one dimension.

\begin{figure}[t]
    \centering
    \includegraphics[width=\columnwidth]
    {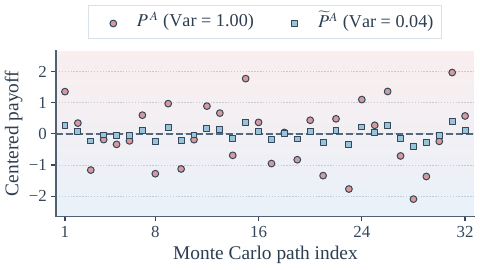}
    \caption{\textbf{Illustration of martingale variance reduction.}
    With an example $q=0.8z_{v^A}$, the corrected payoffs preserve the
    expectation while reducing the theoretical variance by
    a factor of 25.}
    \label{fig:mcv_illustration}
\end{figure}

By It\^o's formula, the fluctuation of $P^A$ around $v^A(t,x)$
is given by the stochastic integral
$\int_t^T C_s^A z_{v^A}(s,X_s^A)^\top dW_s$.
To reduce this fluctuation, we reuse the actor's gradient output $q$
to construct a martingale control variate:
\begin{equation}
\label{eq:mcv}
\widetilde P^A=P^A
-\int_t^T C_s^A q(s,X_s^A)^\top\,dW_s.
\end{equation}
Under standard integrability conditions, the correction has zero
mean, preserving $\mathbb E_{t,x}[\widetilde P^A]=v^A(t,x)$.
The remaining fluctuations depend on the gradient mismatch
$z_{v^A}-q$, so an accurate actor reduces the sampling variance
without requiring an additional network.
Figure~\ref{fig:mcv_illustration} illustrates this effect, and
Section~\ref{sec:theory} establishes the exact variance identity.

The same corrected payoffs provide both value and gradient
supervision. For $M$ independent paths,
\begin{equation}
\label{eq:labels}
\widehat y^A=\frac1M\sum_{i=1}^M\widetilde P_i^A,
\qquad
\widehat z^A=\sigma(t,x)^\top\nabla_x\widehat y^A.
\end{equation}
We compute the gradient label by differentiating through
the simulated paths, weights, source terms, and martingale
correction with respect to $x$, holding the Brownian
increments and actor parameters fixed.

\subsection{Actor Refinement and Inference}

Given labels from the frozen actor $A_j$, we train
$A_\theta=(r_\theta,q_\theta)$ to obtain the next actor
$A_{j+1}$ by minimizing
\begin{equation}
\label{eq:actor_loss}
\begin{aligned}
\mathcal J_j(\theta)
=\mathbb E_{(t,x)\sim\nu}\Big[
&\lambda_y|r_\theta-\widehat y^{A_j}|^2+\frac{\lambda_z}{m}
\|q_\theta-\widehat z^{A_j}\|^2\Big],
\end{aligned}
\end{equation}
where $\nu$ is the training-state distribution and
$m$ is the dimension of $z_u$. The newly fitted actor
then defines the next linear PDE. Thus, the method
iteratively learns from PDE solves generated by its own
previous tangent, without ground-truth solution labels.

\begin{algorithm}[t]
\caption{Tangent-Actor training}
\label{alg:tangent_actor_train}
\begin{tcolorbox}[taalgo]
\begin{algorithmic}[1]
\REQUIRE PDE $(\mathcal L,f,g)$, distribution $\nu$, rounds $J$
\STATE Initialize terminal-aware actor $A_0$
\FOR{$j=0,\ldots,J-1$}
    \STATE Freeze $A_j$ and form its tangent-linear PDE
    \STATE Sample $(t,x)\sim\nu$; form labels \eqref{eq:labels}
    \STATE Fit $A_{j+1}$ using \eqref{eq:actor_loss}
\ENDFOR
\STATE Select $A_\star$ using reference-free validation
\STATE \textbf{return} $A_\star$
\end{algorithmic}
\end{tcolorbox}
\end{algorithm}

\begin{figure}[ht]
    \centering
    \includegraphics[width=0.5\textwidth]
    {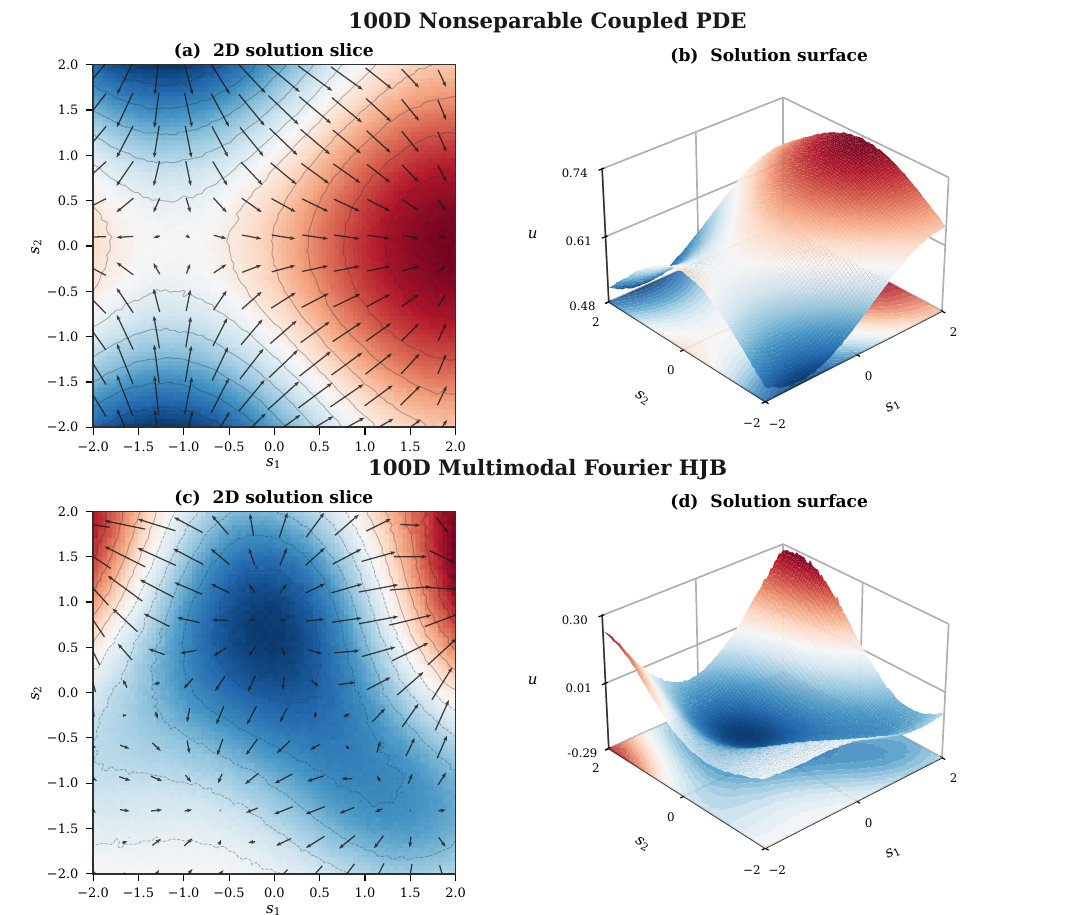}
    \caption{
    \textbf{Additional 100D Tangent-Actor solution examples.}
    }
    \label{fig:additional_solution_examples}
\end{figure}

After training, at a new $(t,x)$ we freeze
the selected actor $A_\star$ and use fresh trajectories to
estimate the solution of its linearized PDE. The final
prediction is the FK--MCV average.
Figure~\ref{fig:additional_solution_examples} shows two further
solution landscapes produced by this procedure.

\begin{algorithm}[t]
\caption{Tangent-Actor inference}
\label{alg:tangent_actor_infer}
\begin{tcolorbox}[taalgo]
\begin{algorithmic}[1]
\REQUIRE Actor $A_\star$, query $(t,x)$, paths $M_{\rm eval}$
\STATE Freeze $A_\star$; simulate fresh FK--MCV payoffs
\STATE $\widehat u(t,x)\gets M_{\rm eval}^{-1}
\sum_{i=1}^{M_{\rm eval}}\widetilde P_i^{A_\star}$
\STATE \textbf{return} $\widehat u(t,x)$
\end{algorithmic}
\end{tcolorbox}
\end{algorithm}

%% file: sections/method.tex
\section{Why Does Tangent-Actor Work?}
\label{sec:theory}

We explain the effectiveness of TA through three theoretical
properties: quadratic solution-error bounds, monotonic actor
improvement for jointly convex or concave drivers, and
Newton-type refinement for general smooth drivers.
Formal assumptions and proofs appear in
Appendix~\ref{app:analysis_proofs}.

\subsection{Actor Consistency and Solution Accuracy}
\label{sec:tangent_accuracy}

For a fixed actor $A=(r,q)$, define the consistency defect
$\delta_A=(v^A-r,z_{v^A}-q)$, which measures the discrepancy
between the actor and its own linear PDE solution.
If $\delta_A=0$ everywhere, the tangent is exact at
$(v^A,z_{v^A})$, so $v^A$ satisfies the original PDE
and equals $u$ by uniqueness.

For approximate consistency, Taylor's theorem bounds
the nonlinear PDE residual of $v^A$:
\begin{align}
\mathcal R_A
&=f(t,x,v^A,z_{v^A})-\mathcal T_A(v^A,z_{v^A}),
\label{eq:tangent_residual}\\
|\mathcal R_A|
&\le \frac{H}{2}\|\delta_A\|^2,
\label{eq:tangent_quadratic_error}
\end{align}
where $H$ bounds the Hessian operator norm of $f$ in its
value and gradient arguments along the segment between
$(r,q)$ and $(v^A,z_{v^A})$.
Under PDE stability with constant $C_T$,
\begin{equation}
\label{eq:solution_error_bound}
\|v^A-u\|_\infty
\le C_T\|\mathcal R_A\|_\infty
\le \frac{C_TH}{2}\|\delta_A\|_\infty^2.
\end{equation}
Thus, actor consistency controls the solution error
quadratically. At inference, we therefore estimate
$v^A$ via Feynman--Kac sampling.

\subsection{Monotonic Actor Improvement}

Consider the exact actor update
$A_{j+1}=(v^{A_j},z_{v^{A_j}})$.
For a jointly concave driver, every tangent provides
an upper bound on the driver. The updated tangent
eliminates the linearization error at the previous
solution. Under the PDE comparison principle, this yields
\begin{equation}
\label{eq:exact_policy_improvement}
u(t,x)\le v^{A_{j+1}}(t,x)\le v^{A_j}(t,x).
\end{equation}
For jointly convex drivers, the inequalities reverse.
Hence, each exact actor update brings the linear PDE
solution closer to the true solution by tightening
a one-sided bound.

\subsection{Newton-Type Refinement}

For general smooth drivers, exact actor refinement
corresponds to Newton iteration on the nonlinear PDE.
Define the nonlinear operator
$\mathcal F(w)=\partial_t w+\mathcal Lw+f(t,x,w,z_w)$.
The updated linear PDE satisfies
\begin{equation}
\mathcal F(v^{A_j})+
D\mathcal F(v^{A_j})[v^{A_{j+1}}-v^{A_j}]=0,
\end{equation}
with the same terminal condition.

Let $e_j=\|(v^{A_j}-u,z_{v^{A_j}}-z_u)\|_\infty$
denote the joint value--gradient error.
Under local smoothness and uniform stability of the
linearized PDE in the value--gradient norm, we obtain
\begin{equation}
e_{j+1}\le C e_j^2.
\end{equation}
This gives local quadratic convergence of exact actor
updates when the initial error is sufficiently small.

%% file: sections/experiments.tex
\section{Experiments}
\label{sec:experiments}

We evaluate Tangent-Actor in two complementary settings:
predicting an entire solution function at unseen states, and solving
individual PDE queries. The benchmarks span $d\in\{20,50,100,200,400\}$
and include gradient-only, value-only, convex/concave, and nonconvex
value--gradient drivers. We compare predictions $\widehat u_i$ with
analytic or independently refined numerical references $u_i^\star$.
We report value RMSE and
$\mathrm{RelMAE}=\sum_i|\widehat u_i-u_i^\star|/\sum_i|u_i^\star|$;
lower is better. Each method is evaluated on the same frozen test
states within a given PDE and dimension. Unless stated otherwise,
the results are fixed-configuration accuracy comparisons rather
than matched-compute comparisons.
Tables~\ref{tab:all_experiment_configs}
and~\ref{tab:additional_experiment_configs} in
Appendix~\ref{app:experimental_configuration} give the primary
benchmark and compute settings, and the supplementary diagnostic
protocols, respectively.

\subsection{Whole-function Accuracy}
\label{sec:exp_whole_function}

\definecolor{TAblue}{RGB}{232,245,226}
\definecolor{PDEdivider}{RGB}{125,132,144}
\definecolor{CellDivider}{RGB}{196,202,210}

\begin{table}[!t]
\centering
\caption{Whole-function accuracy across eight PDEs (160 method cells).
Values are means across three independent training seeds. Within each method,
the upper row is RMSE and the lower row is RelMAE; best values are bolded.}
\label{tab:whole_function_8pde_complete}
\vspace{2pt}
{\fontsize{7.3}{8.6}\selectfont
\setlength{\tabcolsep}{1.1pt}
\renewcommand{\arraystretch}{1.10}
\resizebox{\columnwidth}{!}{%
\begin{tabular}{@{}l!{\color{CellDivider}\vrule width 0.35pt}c!{\color{CellDivider}\vrule width 0.35pt}c!{\color{CellDivider}\vrule width 0.35pt}c!{\color{CellDivider}\vrule width 0.35pt}c!{\color{CellDivider}\vrule width 0.35pt}c!{\hspace{5pt}\color{PDEdivider}\vrule width 0.75pt\hspace{5pt}}c!{\color{CellDivider}\vrule width 0.35pt}c!{\color{CellDivider}\vrule width 0.35pt}c!{\color{CellDivider}\vrule width 0.35pt}c!{\color{CellDivider}\vrule width 0.35pt}c@{}}
\toprule
\textbf{Method} & \multicolumn{5}{c!{\color{PDEdivider}\vrule width 0.75pt}}{\textbf{Radial Log-Terminal HJB}} & \multicolumn{5}{c}{\textbf{OU--Gaussian Mixture HJB}} \\
\cmidrule(lr){2-6}\cmidrule(lr){7-11}
\textbf{Dimension} & $20$ & $50$ & $100$ & $200$ & $400$ & $20$ & $50$ & $100$ & $200$ & $400$ \\
\midrule
\rowcolor{TAblue}
 & \textbf{9.48e-4} & \textbf{5.68e-4} & \textbf{8.14e-4} & \textbf{1.46e-3} & \textbf{9.24e-4} & \textbf{6.18e-2} & \textbf{1.36e-1} & \textbf{2.20e-1} & \textbf{1.40e0} & \textbf{5.16e1} \\
\rowcolor{TAblue}
\multirow{-2}{*}{Tangent-Actor} & \textbf{2.40e-4} & \textbf{1.07e-4} & \textbf{1.25e-4} & \textbf{1.63e-4} & \textbf{8.81e-5} & \textbf{8.28e-4} & \textbf{7.37e-4} & \textbf{5.98e-4} & \textbf{1.21e-3} & \textbf{2.67e-2} \\
\cmidrule(lr){1-11}
\multirow{2}{*}{DPI} & 1.49e-2 & 3.61e-2 & 1.34e-1 & 3.14e-1 & 3.50e-1 & 1.57e0 & 3.06e0 & 1.77e1 & 9.05e1 & 1.45e2 \\
 & 3.61e-3 & 5.73e-3 & 1.74e-2 & 4.66e-2 & 4.88e-2 & 1.64e-2 & 1.41e-2 & 3.94e-2 & 9.81e-2 & 8.78e-2 \\
\cmidrule(lr){1-11}
\multirow{2}{*}{PINN-HTE} & 1.31e-2 & 4.23e-2 & 5.36e-2 & 3.48e-1 & 4.75e-1 & 6.49e-1 & 4.32e0 & 3.87e1 & 9.66e1 & 2.23e2 \\
 & 3.61e-3 & 7.51e-3 & 9.53e-3 & 5.36e-2 & 6.48e-2 & 7.21e-3 & 1.48e-2 & 8.74e-2 & 1.08e-1 & 1.31e-1 \\
\cmidrule(lr){1-11}
\multirow{2}{*}{SDGD-PINN} & 6.09e-3 & 4.66e-2 & 3.99e-2 & 3.88e-2 & 2.92e-2 & 9.93e0 & 2.71e1 & 6.25e1 & 1.51e2 & 3.66e2 \\
 & 1.48e-3 & 8.66e-3 & 6.07e-3 & 4.81e-3 & 3.20e-3 & 1.12e-1 & 1.43e-1 & 1.72e-1 & 2.08e-1 & 2.52e-1 \\
\bottomrule
\addlinespace[7pt]
\toprule
\textbf{Method} & \multicolumn{5}{c!{\color{PDEdivider}\vrule width 0.75pt}}{\textbf{Concave Cubic--Quadratic PDE}} & \multicolumn{5}{c}{\textbf{Convex Cubic--Quadratic PDE}} \\
\cmidrule(lr){2-6}\cmidrule(lr){7-11}
\textbf{Dimension} & $20$ & $50$ & $100$ & $200$ & $400$ & $20$ & $50$ & $100$ & $200$ & $400$ \\
\midrule
\rowcolor{TAblue}
 & \textbf{3.14e-4} & \textbf{3.25e-4} & \textbf{3.23e-4} & \textbf{3.30e-4} & \textbf{3.57e-4} & \textbf{2.14e-4} & \textbf{2.07e-4} & \textbf{2.12e-4} & \textbf{2.32e-4} & \textbf{2.63e-4} \\
\rowcolor{TAblue}
\multirow{-2}{*}{Tangent-Actor} & \textbf{3.57e-4} & \textbf{3.73e-4} & \textbf{3.71e-4} & \textbf{3.76e-4} & \textbf{3.94e-4} & \textbf{3.59e-4} & \textbf{3.37e-4} & \textbf{3.52e-4} & \textbf{3.88e-4} & \textbf{4.38e-4} \\
\cmidrule(lr){1-11}
\multirow{2}{*}{DPI} & 8.81e-4 & 9.67e-4 & 2.14e-3 & 2.76e-3 & 6.82e-3 & 7.28e-4 & 9.71e-4 & 1.86e-3 & 2.93e-3 & 4.09e-3 \\
 & 1.16e-3 & 1.27e-3 & 3.26e-3 & 3.70e-3 & 9.29e-3 & 1.36e-3 & 1.76e-3 & 3.46e-3 & 5.58e-3 & 7.37e-3 \\
\cmidrule(lr){1-11}
\multirow{2}{*}{PINN-HTE} & 3.83e-3 & 2.80e-3 & 3.23e-3 & 3.43e-3 & 5.26e-3 & 1.62e-3 & 2.68e-3 & 3.27e-3 & 4.60e-3 & 5.06e-3 \\
 & 5.72e-3 & 3.99e-3 & 4.20e-3 & 4.73e-3 & 7.27e-3 & 2.89e-3 & 5.07e-3 & 6.11e-3 & 8.69e-3 & 8.93e-3 \\
\cmidrule(lr){1-11}
\multirow{2}{*}{SDGD-PINN} & 2.59e-2 & 1.80e-2 & 2.33e-2 & 2.79e-2 & 2.97e-2 & 1.33e-2 & 1.50e-2 & 1.28e-2 & 1.68e-2 & 1.38e-2 \\
 & 2.96e-2 & 2.11e-2 & 2.77e-2 & 3.70e-2 & 3.95e-2 & 2.29e-2 & 2.44e-2 & 2.18e-2 & 2.72e-2 & 2.21e-2 \\
\bottomrule
\addlinespace[7pt]
\toprule
\textbf{Method} & \multicolumn{5}{c!{\color{PDEdivider}\vrule width 0.75pt}}{\textbf{Oscillatory Value--Gradient PDE}} & \multicolumn{5}{c}{\textbf{Allen--Cahn}} \\
\cmidrule(lr){2-6}\cmidrule(lr){7-11}
\textbf{Dimension} & $20$ & $50$ & $100$ & $200$ & $400$ & $20$ & $50$ & $100$ & $200$ & $400$ \\
\midrule
\rowcolor{TAblue}
 & \textbf{8.13e-4} & \textbf{8.37e-4} & \textbf{8.04e-4} & \textbf{8.87e-4} & \textbf{1.26e-3} & \textbf{1.03e-3} & \textbf{4.29e-4} & \textbf{1.73e-4} & \textbf{6.41e-5} & \textbf{2.15e-5} \\
\rowcolor{TAblue}
\multirow{-2}{*}{Tangent-Actor} & \textbf{1.34e-3} & \textbf{1.33e-3} & \textbf{1.33e-3} & \textbf{1.42e-3} & \textbf{1.87e-3} & \textbf{3.96e-3} & \textbf{3.30e-3} & \textbf{2.57e-3} & \textbf{1.84e-3} & \textbf{1.24e-3} \\
\cmidrule(lr){1-11}
\multirow{2}{*}{DPI} & 1.08e-3 & 1.08e-3 & 1.70e-3 & 5.22e-3 & 6.15e-3 & 1.45e-3 & 1.44e-3 & 1.07e-3 & 9.04e-4 & 4.55e-4 \\
 & 1.65e-3 & 1.64e-3 & 2.80e-3 & 8.05e-3 & 1.05e-2 & 6.03e-3 & 1.31e-2 & 1.83e-2 & 2.92e-2 & 3.02e-2 \\
\cmidrule(lr){1-11}
\multirow{2}{*}{PINN-HTE} & 7.09e-3 & 4.27e-3 & 3.07e-3 & 3.67e-3 & 4.93e-3 & 1.72e-3 & 1.31e-3 & 9.48e-4 & 8.47e-4 & 4.26e-4 \\
 & 1.43e-2 & 7.88e-3 & 5.47e-3 & 6.18e-3 & 8.35e-3 & 7.18e-3 & 1.09e-2 & 1.58e-2 & 2.63e-2 & 2.66e-2 \\
\cmidrule(lr){1-11}
\multirow{2}{*}{SDGD-PINN} & 1.27e-2 & 1.37e-2 & 8.88e-3 & 1.04e-2 & 1.33e-2 & 1.19e-2 & 6.12e-3 & 2.69e-3 & 1.42e-3 & 6.16e-4 \\
 & 1.24e-2 & 1.85e-2 & 1.17e-2 & 1.50e-2 & 2.05e-2 & 4.65e-2 & 4.99e-2 & 4.19e-2 & 4.41e-2 & 3.86e-2 \\
\bottomrule
\addlinespace[7pt]
\toprule
\textbf{Method} & \multicolumn{5}{c!{\color{PDEdivider}\vrule width 0.75pt}}{\textbf{Full-Rank Log-Sum-Exp HJB}} & \multicolumn{5}{c}{\textbf{Fourier--Tanh Coupled PDE}} \\
\cmidrule(lr){2-6}\cmidrule(lr){7-11}
\textbf{Dimension} & $20$ & $50$ & $100$ & $200$ & $400$ & $20$ & $50$ & $100$ & $200$ & $400$ \\
\midrule
\rowcolor{TAblue}
 & 3.57e-4 & \textbf{7.97e-4} & \textbf{7.04e-4} & \textbf{2.02e-3} & \textbf{1.78e-3} & \textbf{2.35e-3} & \textbf{2.22e-3} & \textbf{1.65e-3} & \textbf{4.27e-3} & \textbf{5.09e-3} \\
\rowcolor{TAblue}
\multirow{-2}{*}{Tangent-Actor} & 4.25e-4 & \textbf{5.74e-4} & \textbf{4.78e-4} & \textbf{7.92e-4} & \textbf{6.71e-4} & \textbf{2.82e-3} & \textbf{2.61e-3} & \textbf{8.08e-4} & \textbf{5.88e-3} & \textbf{6.81e-3} \\
\cmidrule(lr){1-11}
\multirow{2}{*}{DPI} & 8.50e-3 & 4.77e-2 & 1.43e-1 & 4.78e-1 & 8.47e-1 & 2.06e-2 & 6.25e-2 & 6.46e-2 & 2.46e-1 & 3.90e-1 \\
 & 1.19e-2 & 4.42e-2 & 1.39e-1 & 2.87e-1 & 5.04e-1 & 2.73e-2 & 8.34e-2 & 3.75e-2 & 4.56e-1 & 7.10e-1 \\
\cmidrule(lr){1-11}
\multirow{2}{*}{PINN-HTE} & 7.33e-3 & 3.36e-2 & 1.92e-1 & 7.53e-1 & 1.37e0 & 4.90e-2 & 6.55e-2 & 7.71e-2 & 2.62e-1 & 4.01e-1 \\
 & 1.03e-2 & 2.89e-2 & 1.89e-1 & 4.56e-1 & 8.33e-1 & 6.48e-2 & 8.95e-2 & 4.33e-2 & 4.75e-1 & 7.21e-1 \\
\cmidrule(lr){1-11}
\multirow{2}{*}{SDGD-PINN} & \textbf{2.43e-4} & 2.23e-3 & 1.13e-2 & 7.49e-2 & 9.41e-2 & 1.35e-2 & 5.13e-2 & 7.41e-2 & 2.09e-1 & 2.33e-1 \\
 & \textbf{2.85e-4} & 1.66e-3 & 9.46e-3 & 3.92e-2 & 5.03e-2 & 1.79e-2 & 6.84e-2 & 4.35e-2 & 3.67e-1 & 4.05e-1 \\
\bottomrule
\end{tabular}
}%
}
\end{table}

\begin{table}[!ht]
\centering
\caption{Single-point accuracy across four PDEs (60 method cells).
Each method has RMSE above RelMAE; best values are bolded. NF denotes
numerical failure of Deep BSDE in the frozen configuration.}
\label{tab:single_point_five_pdes}
\vspace{2pt}
{\fontsize{7.3}{8.6}\selectfont
\setlength{\tabcolsep}{1.1pt}
\renewcommand{\arraystretch}{1.10}
\resizebox{\columnwidth}{!}{%
\begin{tabular}{@{}l!{\color{CellDivider}\vrule width 0.35pt}c!{\color{CellDivider}\vrule width 0.35pt}c!{\color{CellDivider}\vrule width 0.35pt}c!{\color{CellDivider}\vrule width 0.35pt}c!{\color{CellDivider}\vrule width 0.35pt}c!{\hspace{5pt}\color{PDEdivider}\vrule width 0.75pt\hspace{5pt}}c!{\color{CellDivider}\vrule width 0.35pt}c!{\color{CellDivider}\vrule width 0.35pt}c!{\color{CellDivider}\vrule width 0.35pt}c!{\color{CellDivider}\vrule width 0.35pt}c@{}}
\toprule
\textbf{Method} & \multicolumn{5}{c!{\color{PDEdivider}\vrule width 0.75pt}}{\textbf{Allen--Cahn}} & \multicolumn{5}{c}{\textbf{Full-Rank Log-Sum-Exp HJB}} \\
\cmidrule(lr){2-6}\cmidrule(lr){7-11}
\textbf{Dimension} & $20$ & $50$ & $100$ & $200$ & $400$ & $20$ & $50$ & $100$ & $200$ & $400$ \\
\midrule
\rowcolor{TAblue}
 & \textbf{1.47e-4} & \textbf{7.15e-5} & \textbf{5.23e-5} & \textbf{4.97e-5} & \textbf{8.94e-6} & \textbf{7.13e-4} & \textbf{1.42e-3} & \textbf{1.59e-3} & \textbf{4.17e-3} & \textbf{3.63e-3} \\
\rowcolor{TAblue}
\multirow{-2}{*}{Tangent-Actor} & \textbf{9.78e-4} & \textbf{1.08e-3} & \textbf{1.19e-3} & \textbf{3.49e-3} & \textbf{4.94e-4} & \textbf{7.84e-4} & \textbf{8.76e-4} & \textbf{9.04e-4} & \textbf{1.33e-3} & \textbf{1.25e-3} \\
\cmidrule(lr){1-11}
\multirow{2}{*}{FH-MLP} & 1.04e-3 & 4.54e-4 & 2.15e-4 & 1.16e-4 & 5.29e-5 & 8.56e-2 & 2.71e-1 & 5.89e-1 & 1.93e0 & 3.19e0 \\
 & 8.13e-3 & 7.73e-3 & 7.40e-3 & 7.86e-3 & 7.32e-3 & 1.16e-1 & 2.03e-1 & 4.32e-1 & 7.49e-1 & 1.24e0 \\
\cmidrule(lr){1-11}
\multirow{2}{*}{Deep BSDE} & 3.12e-4 & 2.22e-4 & 1.78e-4 & 1.44e-4 & 1.09e-4 & 1.13e-1 & 2.53e-1 & 2.82e-1 & 3.72e-1 & 3.24e-1 \\
 & 2.55e-3 & 3.74e-3 & 6.50e-3 & 1.01e-2 & 1.53e-2 & 1.58e-1 & 1.94e-1 & 2.11e-1 & 1.49e-1 & 1.30e-1 \\
\bottomrule
\addlinespace[7pt]
\toprule
\textbf{Method} & \multicolumn{5}{c!{\color{PDEdivider}\vrule width 0.75pt}}{\textbf{Fourier--Tanh Coupled PDE}} & \multicolumn{5}{c}{\textbf{Joint Nonseparable}} \\
\cmidrule(lr){2-6}\cmidrule(lr){7-11}
\textbf{Dimension} & $20$ & $50$ & $100$ & $200$ & $400$ & $20$ & $50$ & $100$ & $200$ & $400$ \\
\midrule
\rowcolor{TAblue}
 & \textbf{4.25e-3} & \textbf{4.32e-3} & \textbf{3.72e-3} & \textbf{8.69e-3} & \textbf{1.40e-2} & \textbf{1.18e-3} & \textbf{1.06e-3} & \textbf{1.04e-3} & \textbf{1.22e-3} & \textbf{1.24e-3} \\
\rowcolor{TAblue}
\multirow{-2}{*}{Tangent-Actor} & \textbf{6.06e-3} & \textbf{7.25e-3} & \textbf{2.33e-3} & \textbf{1.98e-2} & \textbf{3.15e-2} & \textbf{1.68e-3} & \textbf{1.54e-3} & \textbf{1.49e-3} & \textbf{1.70e-3} & \textbf{1.77e-3} \\
\cmidrule(lr){1-11}
\multirow{2}{*}{FH-MLP} & 3.60e-2 & 4.23e-2 & 1.33e-1 & 1.43e-1 & 2.93e-1 & 1.14e-2 & 2.56e-2 & 5.15e-2 & 1.02e-1 & 2.13e-1 \\
 & 4.98e-2 & 7.21e-2 & 1.07e-1 & 3.56e-1 & 6.37e-1 & 1.46e-2 & 3.44e-2 & 7.39e-2 & 1.41e-1 & 3.00e-1 \\
\cmidrule(lr){1-11}
\multirow{2}{*}{Deep BSDE} & 4.38e-2 & 7.79e-2 & 1.13e-1 & 7.52e-2 & 7.91e-2 & 2.59e-3 & 3.76e-3 & 3.48e-2 & \textit{NF} & \textit{NF} \\
 & 6.95e-2 & 1.45e-1 & 9.37e-2 & 1.94e-1 & 1.73e-1 & 3.35e-3 & 4.46e-3 & 1.77e-2 & \textit{NF} & \textit{NF} \\
\bottomrule
\end{tabular}
}%
}
\end{table}

\paragraph{Baselines and implementation settings.}
We compare Tangent-Actor against Deep Picard Iteration
(DPI), PINN-HTE, and SDGD-PINN using their published
algorithms and source implementations.

For DPI, we follow the gradient-supervised semilinear
setting of \citet[Section~5.2]{han2026dpi}, using
80 Picard iterations, 4,096 training states and
Monte Carlo samples, 16 training epochs per iteration,
and a four-layer, width-128 ELU network.
PINN-HTE follows the corresponding PINN baseline
in the same implementation, with 30,000 training
epochs, 16 Hutchinson probes, and a soft terminal
penalty of weight 10.
For the OU--Gaussian Mixture HJB, we instead retain
the authors' specialized PISGradNet configurations,
including 40 Picard iterations for DPI and
20,000 epochs for PINN-HTE. For SDGD-PINN, we follow \citet{hu2024sdgd},
retaining its three-layer, width-1024 tanh network
and 10,000 training epochs. We use the published
adversarial HJB setting for HJB-type equations,
with up to 100 sampled training coordinates and
20-step PGD using 10 coordinates.
For the remaining semilinear PDEs, we follow the
authors' SDE-based setting, using 100 trajectories,
20 time steps, and 10 sampled derivative coordinates.

These baselines retain their source-defined
architectures, objectives, and optimization budgets.
We substitute the PDE coefficients, terminal conditions,
time horizons, and state dimensions required by each
benchmark, without introducing Tangent-Actor-specific
features or oracle reduced coordinates.
Thus, the comparisons are source-faithful transfers
to a common whole-function task rather than
reproductions of every method's original benchmark.

\begin{figure*}[t]
    \centering
    \includegraphics[width=1.03\textwidth]{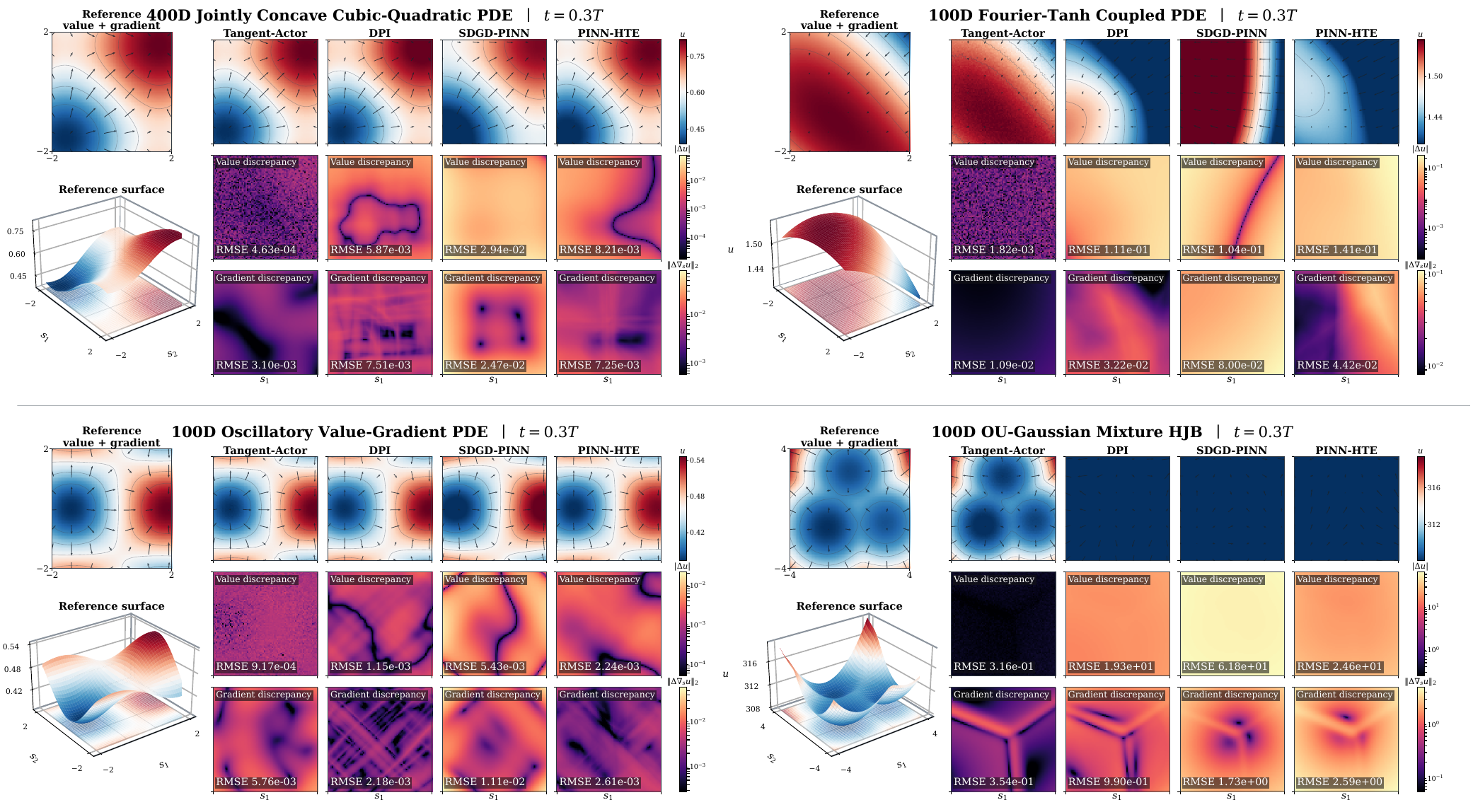}
    \caption{
    \textbf{Solution landscapes and errors}   }
    \label{fig:solution_landscapes}
\end{figure*}

\paragraph{Evaluation protocol and results.}
We evaluate eight PDEs with value-only, gradient-only,
or coupled drivers in dimensions 20, 50, 100, 200,
and 400.
Each method learns a reusable predictor evaluated on
the same frozen test states within each setting.
Tangent-Actor uses four actor-refinement updates
and selects its checkpoint through reference-free
validation. For each method and setting, we report the mean
over three independent training seeds. Ground truth is
reserved for evaluation.

Table~\ref{tab:whole_function_8pde_complete}
shows that Tangent-Actor achieves the lowest RMSE
in 39 of 40 PDE--dimension settings.
The exception is the 20D Full-Rank Log-Sum-Exp HJB,
where SDGD-PINN performs best.
The improvement extends beyond convex or concave
drivers: on the 100D oscillatory value--gradient PDE,
Tangent-Actor achieves RMSE $8.04\times10^{-4}$,
compared with $1.70\times10^{-3}$ for the
strongest baseline.
For benchmarks with known low-dimensional structure,
that structure is used only to construct independent
references; all neural solvers receive the full
$d$-dimensional state.
Table~\ref{tab:direct_value_head_three_pdes} compares the actor's
direct value head with the baselines on matched whole-function
test banks, isolating its accuracy before FK--MCV evaluation.

\paragraph{Solution landscapes.}
To complement the quantitative results in
Table~\ref{tab:whole_function_8pde_complete},
Figure~\ref{fig:solution_landscapes} visualizes
two-dimensional slices of four high-dimensional
PDE solutions. Tangent-Actor closely reproduces
the reference value landscapes and achieves the
lowest slice-wise value RMSE across all four
examples. The improvement is particularly
pronounced on the Fourier--Tanh and OU--GMM
benchmarks, where the baselines exhibit substantial
deviations from the reference solutions.
The gradient discrepancy maps provide a more
nuanced picture: Tangent-Actor generally captures
the gradient structure well, although DPI achieves
lower gradient error on the nonconvex coupled PDE.
These visualizations illustrate the spatial
accuracy underlying the whole-function results.

\subsection{Single-point Accuracy}
\label{sec:exp_single_point}

\paragraph{Baselines and implementation settings.}
We further compare Tangent-Actor with two established
single-point solvers: full-history MLP (FH-MLP)
\citep{hutzenthaler2020gradient} and Deep BSDE
\citep{han2018deepbsde}.

For FH-MLP, we implement the standard full-history
recursive Monte Carlo estimator, including multilevel
telescoping and Bismut-type gradient estimation
when required by the nonlinear driver.
The primary comparison uses the fixed Picard depth
$n=3$ and branching parameter $M=16$, with
10 independent Monte Carlo replicates.
We retain the unmodified recursive estimator,
without value clipping or gradient-weight truncation.

\begin{figure*}[t]
    \centering
    \includegraphics[width=\textwidth]
    {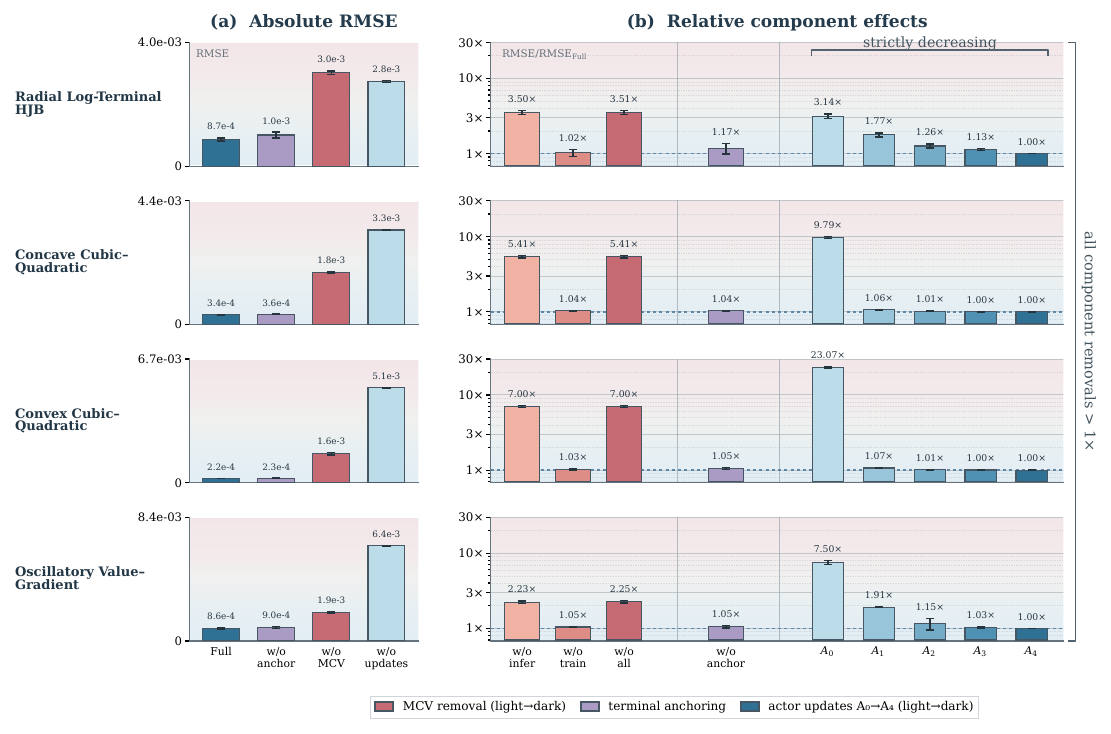}
    \caption{\textbf{Component ablation across
    four PDEs.}
}
    \label{fig:component_ablation}
\end{figure*}

\begin{table*}[!t]
\centering
\caption{Component ablation on four 100D PDEs. Entries are whole-function
value RMSE (mean $\pm$ sample standard deviation across three training
seeds). The fixed-$A_0$ row summarizes two independent inference replicates.
The MCV ablation removes MCV during both training and inference.}
\label{tab:final-component-ablation}
\resizebox{\textwidth}{!}{%
\begin{tabular}{lcccc}
\toprule
Method & Radial Log-Terminal HJB & Concave Cubic--Quadratic & Convex Cubic--Quadratic & Oscillatory Value--Gradient \\
\midrule
Tangent-Actor (Full) & $\mathbf{8.68e-04 \pm 5.63e-05}$ & $\mathbf{3.42e-04 \pm 9.78e-06}$ & $\mathbf{2.23e-04 \pm 5.02e-06}$ & $\mathbf{8.58e-04 \pm 4.67e-05}$ \\
w/o MCV & $3.04e-03 \pm 5.58e-05$ & $1.85e-03 \pm 1.51e-05$ & $1.56e-03 \pm 7.41e-05$ & $1.93e-03 \pm 4.86e-05$ \\
w/o Terminal Anchoring & $1.01e-03 \pm 9.35e-05$ & $3.56e-04 \pm 1.10e-05$ & $2.34e-04 \pm 7.93e-06$ & $9.01e-04 \pm 7.22e-05$ \\
w/o Tangent Updates & $2.75e-03 \pm 3.35e-05$ & $3.35e-03 \pm 2.38e-05$ & $5.14e-03 \pm 1.64e-05$ & $6.44e-03 \pm 1.56e-06$ \\
\bottomrule
\end{tabular}%
}
\end{table*}

For Deep BSDE, we follow the authors' released
single-initial-state implementation.
We retain a trainable scalar initial value $Y_0$,
an initial gradient $Z_0$, and 19 separate
time-dependent gradient networks over 20 Euler steps.
Each network has two hidden layers of width $d+10$,
with batch normalization.
We use the source-family training schedules:
2,000 optimization steps for the HJB-type and
coupled problems, and 4,000 for Allen--Cahn.
Only the PDE specification and requested initial
state are changed. Each query is solved by a
separately initialized and trained Deep BSDE model,
rather than an amortized predictor.

% \begin{figure*}[t]
%     \centering
%     \includegraphics[width=\textwidth]{pic/2nd1pde.pdf}
%     \caption{
%     \textbf{Solution landscapes and errors}   }
%     \label{fig:solution_landscapes}
% \end{figure*}

\paragraph{Evaluation protocol and results.}
We evaluate 32 fixed time-zero queries per
PDE--dimension setting. Tangent-Actor trains one
actor per setting and reuses it for all queries,
with 1,024 FK--MCV paths and 64 Euler steps
at inference. FH-MLP independently evaluates
each query, whereas Deep BSDE independently
optimizes a new model for each initial state.
All methods are evaluated against the same
reference values.

Table~\ref{tab:single_point_five_pdes}
reports the results across four PDEs and five
dimensions. Tangent-Actor achieves the lowest
RMSE in all 20 PDE--dimension settings.
The advantage is particularly pronounced on
the Full-Rank Log-Sum-Exp HJB, while Deep BSDE
encounters numerical failures on Joint
Nonseparable at $d\in\{200,400\}$.
These are fixed-configuration accuracy comparisons,
rather than matched-compute comparisons.
Full training, evaluation, and hardware configurations are given in
Appendix~\ref{app:experimental_configuration}.

\subsection{Component Ablations}
\label{sec:exp_ablation}

Which ingredients account for the improvements? We ablate
martingale control variates (MCV), terminal anchoring, and actor
refinement on four 100D PDEs (Figure~\ref{fig:component_ablation}).
Removing MCV only at inference increases RMSE by
$2.23$--$7.00\times$, while removing it only during training
changes RMSE by $1.02$--$1.05\times$; removing it at both
stages closely tracks the inference-only ablation.
Replacing the learned tangent by its initial actor $A_0$
increases RMSE by $3.14$--$23.07\times$.
Most improvement occurs in the first actor update, with
smaller, problem-dependent gains from later iterations.
Terminal anchoring has a more modest effect
($1.04$--$1.17\times$). Thus, the largest observed gains
come from learning the tangent and correcting inference-time
sampling noise, not from a universally large benefit of every
training component.
Table~\ref{tab:final-component-ablation} gives the final RMSE
for each ablated component. Appendix~\ref{app:budget_sensitivity}
also reports the crossed training/inference MCV errors and the
actor-update trajectory (Tables~\ref{tab:component-ablation-raw}
and~\ref{tab:tangent-update-raw}).

\subsection{Computational Cost and Budget Sensitivity}
\label{sec:exp_compute}

The accuracy tables do not by themselves establish computational
speedups. On the 100D Fourier--Tanh Coupled PDE, H100 training
takes approximately $22.6$, $10.6$, $4.8$, and $54.1$ minutes
for Tangent-Actor, DPI, PINN-HTE, and SDGD-PINN, respectively:
Tangent-Actor is not the fastest method in training time.
To examine whether increasing baseline budgets closes the accuracy
gap, we vary iteration counts, stochastic-estimation resources,
and optimization or discretization budgets on two 100D PDEs.
Appendix~\ref{app:budget_sensitivity} reports the three-seed
budget sweeps in Table~\ref{tab:baseline_budget_sensitivity};
their responses to larger budgets are nonmonotone. Within the tested
single-axis grids, DPI and PINN-HTE do not reach Tangent-Actor's
reported accuracy, even at training times up to 24 and 27 minutes.
Deep BSDE reaches up to 90 minutes on 64 independently trained
queries; those results are not paired with the whole-function test
bank. Joint tuning could change these comparisons, but the observed
gaps are not explained by any single budget increase tested here.

% Pending separate study: insert the finalized 100D B6
% FH-MLP enlarged-M accuracy-vs-total-compute frontier here
% only after the running configuration sweep and its audit finish.

%% file: sections/limitations.tex
\section{Limitations and Scope}\label{sec:limitations}

The affine tangent construction applies to smooth semilinear drivers
without requiring convexity or concavity. The monotone-improvement
guarantee in~\eqref{eq:exact_policy_improvement} requires joint concavity or convexity on the relevant
region; for general drivers, our error bound instead relies on actor
consistency and PDE stability. These results do not extend automatically
to fully nonlinear PDEs. Monotone improvement assumes exact solutions of
the frozen linear PDEs; learned actor updates may not improve monotonically
or converge from arbitrary initialization. Pathwise gradient labels require
differentiable trajectories and sufficiently regular data, and
differentiating through many simulation steps may be memory-intensive.
The martingale control variate can increase variance when the actor
gradient poorly approximates the gradient of the linearized PDE solution
$v^A$. Neither this correction nor terminal anchoring removes weak Euler
bias, approximation error, or optimizer error. The method offers no
dimension-free accuracy or complexity guarantee without additional
assumptions.

%% file: sections/conclusion.tex
\section{Conclusion}\label{sec:conclusion}
Tangent-Actor replaces recursive nonlinear evaluation with a sequence of
linear PDE solves, using their values and pathwise gradients to refine a
reusable actor. Its gradient also serves as a martingale control variate.
Actor consistency bounds the error of the exact linear PDE solution;
the finite-step decomposition separates this error and discretization
from sampling variance. Under the evaluated fixed configurations,
Tangent-Actor has the lowest whole-function RMSE in 39 of 40
PDE--dimension settings, averaged over three training seeds, and the
lowest single-point RMSE in all 20 settings. Matched-compute efficiency
and convergence of learned actor updates remain open questions.

\section*{AI Disclosure Statement}
OpenAI Codex assisted with revising the manuscript's exposition, including
the presentation of the theoretical results. The revisions were checked
against the existing equations and experimental tables.

\section*{Impact Statement}
This work concerns numerical methods for PDEs with potential applications in stochastic control and quantitative modeling. Numerical error and uncertified neural convergence may be consequential in downstream decision systems; deployment in high-stakes settings requires independent reference validation, stability checks, and task-specific error controls.

%% file: appendix/examples.tex
\section{Higher FH-MLP Budgets and Dimension Scaling}
\label{app:mlp_budget}
\begin{figure}[!h]
    \centering
    \includegraphics[width=0.5\textwidth]{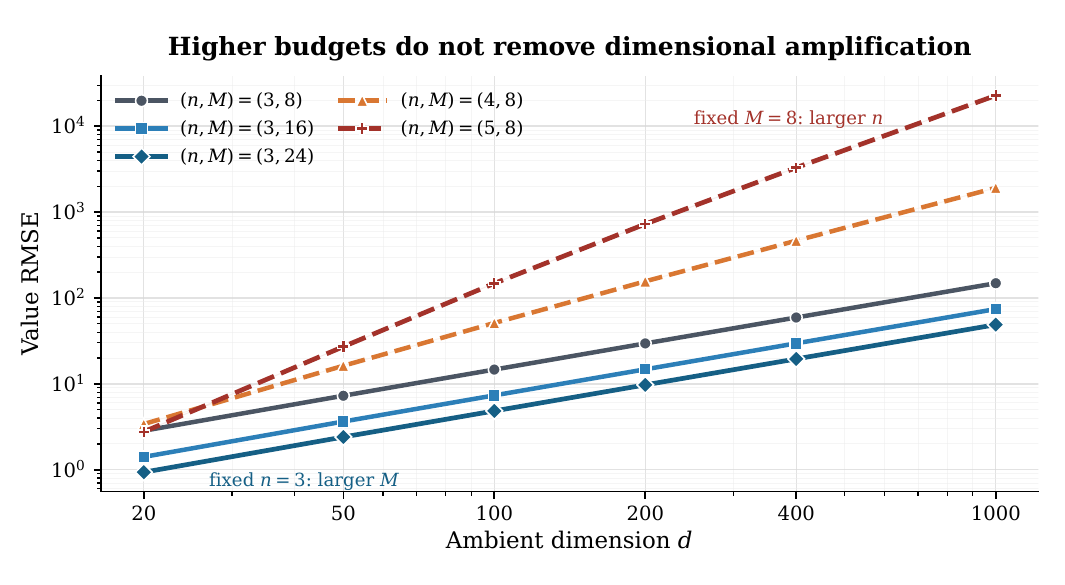}

    \label{fig:highbudget}
\end{figure}
\begin{table}[!ht]
\centering
\caption{Full-History MLP depth--sampling sweep across 30
configuration--dimension cells. Each configuration has value RMSE above
RelMAE; best values are bolded. Every cell uses 512 independent raw
recursions.}
\label{tab:hn_fhmlp_budget_depth_sweep}
\vspace{2pt}
{\fontsize{7.3}{8.6}\selectfont
\setlength{\tabcolsep}{1.8pt}
\renewcommand{\arraystretch}{1.10}
\resizebox{\columnwidth}{!}{%
\begin{tabular}{@{}l!{\color{CellDivider}\vrule width 0.35pt}c!{\color{CellDivider}\vrule width 0.35pt}c!{\color{CellDivider}\vrule width 0.35pt}c!{\color{CellDivider}\vrule width 0.35pt}c!{\color{CellDivider}\vrule width 0.35pt}c!{\color{CellDivider}\vrule width 0.35pt}c@{}}
\toprule
\textbf{Configuration} & \multicolumn{6}{c}{\textbf{Ambient dimension $d$}} \\
\cmidrule(lr){2-7}
\textbf{$(n,M)$} & $20$ & $50$ & $100$ & $200$ & $400$ & $1000$ \\
\midrule
\multirow{2}{*}{$(3,8)$}
 & 2.84e0 & 7.27e0 & 1.47e1 & 2.95e1 & 5.92e1 & 1.48e2 \\
 & 3.52e0 & 9.02e0 & 1.82e1 & 3.66e1 & 7.34e1 & 1.84e2 \\
\cmidrule(lr){1-7}
\multirow{2}{*}{$(3,16)$}
 & 1.41e0 & 3.64e0 & 7.34e0 & 1.48e1 & 2.96e1 & 7.42e1 \\
 & 1.76e0 & 4.54e0 & 9.16e0 & 1.84e1 & 3.69e1 & 9.25e1 \\
\cmidrule(lr){1-7}
\multirow{2}{*}{$(3,24)$}
 & \textbf{9.36e-1} & \textbf{2.41e0} & \textbf{4.84e0} & \textbf{9.73e0} & \textbf{1.95e1} & \textbf{4.89e1} \\
 & \textbf{1.17e0} & \textbf{3.01e0} & \textbf{6.05e0} & \textbf{1.22e1} & \textbf{2.44e1} & \textbf{6.10e1} \\
\cmidrule(lr){1-7}
\multirow{2}{*}{$(4,8)$}
 & 3.41e0 & 1.62e1 & 5.11e1 & 1.56e2 & 4.64e2 & 1.91e3 \\
 & 4.22e0 & 2.01e1 & 6.34e1 & 1.93e2 & 5.75e2 & 2.37e3 \\
\cmidrule(lr){1-7}
\multirow{2}{*}{$(5,8)$}
 & 2.76e0 & 2.71e1 & 1.48e2 & 7.25e2 & 3.29e3 & 2.28e4 \\
 & 3.41e0 & 3.35e1 & 1.83e2 & 8.95e2 & 4.06e3 & 2.81e4 \\
\bottomrule
\end{tabular}
}%
}
\end{table}
\section{Direct Output from the Tangent--Actor Value Head}
Tables~\ref{tab:direct_value_head_three_pdes}
and~\ref{tab:joint_nonseparable_value_head} isolate the selected actor's
deterministic value head from the final FK--MCV evaluation. On the matched
960-state whole-function banks, the head ranks first in $6/15$ cells and
among the top two in $14/15$; it wins $35/45$ pairwise comparisons against
DPI, PINN--HTE, and SDGD-PINN. In the separate 32-state Joint Nonseparable
experiment, its RMSE is below FH-MLP in all five dimensions and below
all three valid Deep BSDE results. FK--MCV improves on the direct head
in all five dimensions. The two tables use different state banks and
replication protocols, so their absolute errors are not directly comparable.
\begin{table*}[!t]
\centering
\caption{Whole-function value RMSE of the frozen direct Tangent-Actor
value head across three PDEs and five dimensions (60 method cells).
Comparisons within each PDE--dimension cell use the same frozen state bank;
best values are bolded and second-best values are underlined. The final
FK--MCV estimator is intentionally excluded
because this table isolates the accuracy of the learned value head itself.}
\label{tab:direct_value_head_three_pdes}
\vspace{2pt}
{\fontsize{6.8}{8.0}\selectfont
\setlength{\tabcolsep}{0.95pt}
\renewcommand{\arraystretch}{1.10}
\resizebox{\textwidth}{!}{%
\begin{tabular}{@{}l
!{\color{CellDivider}\vrule width 0.35pt}c
!{\color{CellDivider}\vrule width 0.35pt}c
!{\color{CellDivider}\vrule width 0.35pt}c
!{\color{CellDivider}\vrule width 0.35pt}c
!{\color{CellDivider}\vrule width 0.35pt}c
!{\hspace{5pt}\color{PDEdivider}\vrule width 0.75pt\hspace{5pt}}c
!{\color{CellDivider}\vrule width 0.35pt}c
!{\color{CellDivider}\vrule width 0.35pt}c
!{\color{CellDivider}\vrule width 0.35pt}c
!{\color{CellDivider}\vrule width 0.35pt}c
!{\hspace{5pt}\color{PDEdivider}\vrule width 0.75pt\hspace{5pt}}c
!{\color{CellDivider}\vrule width 0.35pt}c
!{\color{CellDivider}\vrule width 0.35pt}c
!{\color{CellDivider}\vrule width 0.35pt}c
!{\color{CellDivider}\vrule width 0.35pt}c@{}}
\toprule
\textbf{Method}
& \multicolumn{5}{c!{\hspace{5pt}\color{PDEdivider}\vrule width 0.75pt\hspace{5pt}}}{\textbf{Concave Cubic--Quadratic PDE}}
& \multicolumn{5}{c!{\hspace{5pt}\color{PDEdivider}\vrule width 0.75pt\hspace{5pt}}}{\textbf{Convex Cubic--Quadratic PDE}}
& \multicolumn{5}{c}{\textbf{Fourier--Tanh Coupled PDE}} \\
\cmidrule(lr){2-6}\cmidrule(lr){7-11}\cmidrule(lr){12-16}
\textbf{Dimension}
& $20$ & $50$ & $100$ & $200$ & $400$
& $20$ & $50$ & $100$ & $200$ & $400$
& $20$ & $50$ & $100$ & $200$ & $400$ \\
\midrule
\rowcolor{TAblue}
Direct value head
& \underline{9.86e-4} & \underline{1.18e-3} & \underline{2.36e-3} & \underline{3.11e-3} & \underline{5.29e-3}
& \textbf{5.79e-4} & \underline{1.23e-3} & \underline{1.97e-3} & \underline{4.13e-3} & 7.59e-3
& \textbf{7.12e-3} & \textbf{1.47e-2} & \textbf{1.18e-2} & \textbf{4.29e-2} & \textbf{5.98e-2} \\
\cmidrule(lr){1-16}
DPI
& \textbf{8.81e-4} & \textbf{9.67e-4} & \textbf{2.14e-3} & \textbf{2.76e-3} & 6.82e-3
& \underline{7.28e-4} & \textbf{9.71e-4} & \textbf{1.86e-3} & \textbf{2.93e-3} & \textbf{4.09e-3}
& 2.06e-2 & 6.25e-2 & \underline{6.46e-2} & 2.46e-1 & 3.90e-1 \\
\cmidrule(lr){1-16}
PINN-HTE
& 3.83e-3 & 2.80e-3 & 3.23e-3 & 3.43e-3 & \textbf{5.26e-3}
& 1.62e-3 & 2.68e-3 & 3.27e-3 & 4.60e-3 & \underline{5.06e-3}
& 4.90e-2 & 6.55e-2 & 7.71e-2 & 2.62e-1 & 4.01e-1 \\
\cmidrule(lr){1-16}
SDGD-PINN
& 2.59e-2 & 1.80e-2 & 2.33e-2 & 2.79e-2 & 2.97e-2
& 1.33e-2 & 1.50e-2 & 1.28e-2 & 1.68e-2 & 1.38e-2
& \underline{1.35e-2} & \underline{5.13e-2} & 7.41e-2 & \underline{2.09e-1} & \underline{2.33e-1} \\
\bottomrule
\end{tabular}%
}%
}
\end{table*}

\begin{table}[t]
\centering
\caption{Single-point value accuracy for the Joint Nonseparable PDE.
Each method has RMSE above RelMAE. The direct value head is the
deterministic output of the formally selected seed-0 Actor on the same
32-state frozen query bank. Best valid values are bolded. NF denotes
numerical failure of Deep BSDE in the frozen configuration.}
\label{tab:joint_nonseparable_value_head}
\vspace{2pt}
{\fontsize{7.3}{8.6}\selectfont
\setlength{\tabcolsep}{1.8pt}
\renewcommand{\arraystretch}{1.10}
\resizebox{\columnwidth}{!}{%
\begin{tabular}{
@{}l
!{\color{CellDivider}\vrule width 0.35pt}c
!{\color{CellDivider}\vrule width 0.35pt}c
!{\color{CellDivider}\vrule width 0.35pt}c
!{\color{CellDivider}\vrule width 0.35pt}c
!{\color{CellDivider}\vrule width 0.35pt}c@{}
}
\toprule
\textbf{Method}
& \multicolumn{5}{c}{\textbf{Ambient dimension $d$}} \\
\cmidrule(lr){2-6}
& $20$ & $50$ & $100$ & $200$ & $400$ \\
\midrule

\rowcolor{TAblue!40}
& 2.46e-3 & 2.97e-3 & 3.52e-3 & 6.69e-3 & 1.28e-2 \\
\rowcolor{TAblue!40}
\multirow{-2}{*}{Direct value head}
& 3.61e-3 & 3.55e-3 & 3.83e-3 & 8.28e-3 & 1.57e-2 \\

\cmidrule(lr){1-6}

\rowcolor{TAblue}
& \textbf{1.18e-3} & \textbf{1.06e-3} & \textbf{1.04e-3}
& \textbf{1.22e-3} & \textbf{1.24e-3} \\
\rowcolor{TAblue}
\multirow{-2}{*}{Full TA (FK--MCV)}
& \textbf{1.68e-3} & \textbf{1.54e-3} & \textbf{1.49e-3}
& \textbf{1.70e-3} & \textbf{1.77e-3} \\

\cmidrule(lr){1-6}

& 1.14e-2 & 2.56e-2 & 5.15e-2 & 1.02e-1 & 2.13e-1 \\
\multirow{-2}{*}{FH-MLP}
& 1.46e-2 & 3.44e-2 & 7.39e-2 & 1.41e-1 & 3.00e-1 \\

\cmidrule(lr){1-6}

& 2.59e-3 & 3.76e-3 & 3.48e-2 & \textit{NF} & \textit{NF} \\
\multirow{-2}{*}{Deep BSDE}
& 3.35e-3 & 4.46e-3 & 1.77e-2 & \textit{NF} & \textit{NF} \\

\bottomrule
\end{tabular}%
}%
}
\end{table}

\section{Feynman--Kac and Picard Iteration: Two Examples}
\label{app:mlp_tutorial}

The following one-dimensional examples explain the distinction
between nonlinear Picard recursion and the linear evaluation
used by Tangent--Actor.

\subsection{Nonlinear Feynman--Kac and Picard iteration}
\label{app:fk_mlp}
Consider
\begin{equation}
\label{eq:mlp_example}
u_t+\tfrac12u_{xx}+f(u)=0,\qquad u(T,x)=g(x),
\end{equation}
and a Brownian path $X_s=x+W_s-W_t$. It\^o's formula gives
$du(s,X_s)=-f(u(s,X_s))\,ds+u_x(s,X_s)\,dW_s$.
The stochastic integral has mean zero, so
\begin{equation}
\label{eq:mlp_fk}
u(t,x)=\mathbb E\left[g(X_T)+\int_t^T f(u(s,X_s))\,ds\right].
\end{equation}
The unknown $u$ remains inside the expectation. Starting with
$u_0=0$, Picard iteration replaces it by the preceding iterate:
\begin{equation}
\label{eq:mlp_picard}
u_{n+1}(t,x)=\mathbb E\left[
g(X_T)+\int_t^T f(u_n(s,X_s))\,ds\right].
\end{equation}
Monte Carlo evaluation of later iterates calls earlier ones at
random intermediate states, producing nested simulations.
Full-History MLP exploits the telescoping identity
\begin{equation}
\label{eq:mlp_telescoping}
f(u_n)=f(u_0)+\sum_{\ell=1}^n
\bigl[f(u_\ell)-f(u_{\ell-1})\bigr]
\end{equation}
to sample cheaper lower levels more often than higher-level
corrections. The same recursion applies when the driver also
depends on time, state, and gradient.

\subsection{Linear Feynman--Kac after freezing the actor}
\label{app:fk_linear}
For comparison, let the coefficients $b,c,h$ be known and consider
\begin{equation}
\label{eq:linear_fk_example}
\begin{gathered}
v_t+\tfrac12v_{xx}+b(t,x)v_x\\
{}+c(t,x)v+h(t,x)=0,\qquad v(T,x)=g(x).
\end{gathered}
\end{equation}
Let $X_t=x$ and $dX_s=b(s,X_s)\,ds+dW_s$.
The weight $C_s=\exp(\int_t^s c(r,X_r)\,dr)$
accounts for the $cv$ term. The product rule yields
\begin{equation}
\label{eq:linear_fk_ito}
d(C_sv(s,X_s))=-C_sh(s,X_s)\,ds
+C_sv_x(s,X_s)\,dW_s.
\end{equation}
Taking expectations gives
\begin{equation}
\label{eq:linear_fk_representation}
v(t,x)=\mathbb E\left[C_Tg(X_T)
+\int_t^T C_sh(s,X_s)\,ds\right].
\end{equation}
Everything inside this expectation is known once $b,c,h$ are
fixed; no recursive evaluation of $v$ is needed.

In Tangent--Actor, the frozen actor $A$ supplies these
coefficients through $\mathcal T_A(y,z)=c_Ay+b_A^\top z+h_A$.
The controlled diffusion uses drift $\mu+\sigma b_A$,
and Equation~\eqref{eq:fk} is the corresponding
high-dimensional Feynman--Kac formula. Its path payoff $P^A$
fluctuates around $v^A(t,x)$ through a stochastic integral of
$z_{v^A}$. The learned gradient $q$ approximates that
integrand, giving the martingale correction in
Equation~\eqref{eq:mcv}; its exact variance identity is
proved in Proposition~\ref{prop:app:mcv_variance}.

%% file: appendix/table.tex
\begin{table*}[t]
\centering
\caption{Baseline accuracy under increased computational budgets on two 100D PDEs.
Each cell reports $10^3\times$RMSE (mean $\pm$ seed SD); the second line gives
varied hyperparameter / training time (min). C0: iteration budget;
C1: stochastic-estimation budget; C2: optimization, sampling, or discretization budget.}
\label{tab:baseline_budget_sensitivity}
\vspace{2pt}
\begingroup
\definecolor{BudgetDivider}{RGB}{190,199,210}
\definecolor{BudgetPDEDivider}{RGB}{128,142,156}
\fontsize{7.6}{8.9}\selectfont
\setlength{\tabcolsep}{3pt}
\renewcommand{\arraystretch}{1.04}
\newcommand{\BudgetCell}[3]{%
  \shortstack[c]{$#1$\\[-1pt]
  {\fontsize{6.7}{7.2}\selectfont $#2\,/\,#3$}}}
\begin{tabular*}{\textwidth}{@
  {\extracolsep{\fill}}ll
  c!{\color{BudgetDivider}\vrule width .28pt}c!{\color{BudgetDivider}\vrule width .28pt}c
  !{\color{BudgetPDEDivider}\vrule width .5pt}
  c!{\color{BudgetDivider}\vrule width .28pt}c!{\color{BudgetDivider}\vrule width .28pt}c
  @{} }
\toprule
 & & \multicolumn{3}{c}{\textbf{Full-Rank Log-Sum-Exp HJB}}
     & \multicolumn{3}{c}{\textbf{Fourier--Tanh Coupled PDE}} \\
\cmidrule(lr){3-5}\cmidrule(lr){6-8}
\textbf{Axis} & \textbf{Method} & \textbf{L1} & \textbf{L2} & \textbf{L3}
 & \textbf{L1} & \textbf{L2} & \textbf{L3} \\
\midrule
\multirow{3}{*}{\textbf{C0}} & DPI & \BudgetCell{137.4\pm12.9}{80}{6.2} & \BudgetCell{148.9\pm65.8}{160}{13.1} & \BudgetCell{184.3\pm67.9}{320}{24.4} & \BudgetCell{110.8\pm33.3}{80}{4.7} & \BudgetCell{99.4\pm61.1}{160}{9.3} & \BudgetCell{63.2\pm14.6}{320}{18.5} \\
\cmidrule(lr){2-8}
 & PINN--HTE & \BudgetCell{217.9\pm54.3}{30\mathrm{k}}{3.3} & \BudgetCell{120.0\pm21.8}{60\mathrm{k}}{6.6} & \BudgetCell{186.2\pm52.4}{120\mathrm{k}}{13.2} & \BudgetCell{70.3\pm9.5}{30\mathrm{k}}{3.4} & \BudgetCell{77.3\pm13.4}{60\mathrm{k}}{6.7} & \BudgetCell{87.7\pm8.6}{120\mathrm{k}}{13.5} \\
\cmidrule(lr){2-8}
 & Deep BSDE & \BudgetCell{164.8\pm0.9}{1\mathrm{k}}{21.5} & \BudgetCell{160.1\pm1.0}{2\mathrm{k}}{43.0} & \BudgetCell{144.7\pm0.6}{4\mathrm{k}}{85.8} & \BudgetCell{76.7\pm3.3}{1\mathrm{k}}{22.6} & \BudgetCell{74.1\pm0.8}{2\mathrm{k}}{45.1} & \BudgetCell{59.5\pm1.4}{4\mathrm{k}}{89.9} \\
\midrule
\multirow{3}{*}{\textbf{C1}} & DPI & \BudgetCell{161.6\pm39.6}{512}{5.1} & \BudgetCell{143.9\pm16.6}{16{,}384}{7.6} & \BudgetCell{132.8\pm25.9}{32{,}768}{10.9} & \BudgetCell{76.7\pm3.8}{512}{4.1} & \BudgetCell{93.7\pm30.2}{16{,}384}{8.2} & \BudgetCell{115.2\pm61.1}{32{,}768}{8.6} \\
\cmidrule(lr){2-8}
 & PINN--HTE & \BudgetCell{155.9\pm88.2}{64}{7.1} & \BudgetCell{205.9\pm147.9}{128}{8.6} & \BudgetCell{199.6\pm18.1}{256}{26.6} & \BudgetCell{103.5\pm38.0}{4}{3.4} & \BudgetCell{87.5\pm11.3}{64}{7.3} & \BudgetCell{76.9\pm5.4}{128}{8.6} \\
\cmidrule(lr){2-8}
 & Deep BSDE & \BudgetCell{161.2\pm1.5}{32}{42.2} & \BudgetCell{160.1\pm1.0}{64}{43.0} & \BudgetCell{158.1\pm0.3}{128}{45.9} & \BudgetCell{74.6\pm1.9}{32}{44.5} & \BudgetCell{74.1\pm0.8}{64}{45.1} & \BudgetCell{66.9\pm0.8}{128}{44.3} \\
\midrule
\multirow{3}{*}{\textbf{C2}} & DPI & \BudgetCell{142.7\pm18.0}{4}{3.3} & \BudgetCell{155.3\pm4.9}{32}{6.2} & \BudgetCell{108.2\pm20.9}{64}{9.6} & \BudgetCell{110.8\pm33.3}{16}{5.0} & \BudgetCell{97.4\pm23.7}{64}{9.4} & \BudgetCell{63.9\pm8.8}{128}{16.2} \\
\cmidrule(lr){2-8}
 & PINN--HTE & \BudgetCell{217.9\pm54.3}{512}{3.4} & \BudgetCell{123.3\pm46.7}{2{,}048}{12.8} & \BudgetCell{136.1\pm28.4}{4{,}096}{25.6} & \BudgetCell{93.7\pm20.1}{256}{3.3} & \BudgetCell{77.9\pm19.7}{2{,}048}{13.4} & \BudgetCell{68.1\pm10.3}{4{,}096}{25.8} \\
\cmidrule(lr){2-8}
 & Deep BSDE & \BudgetCell{147.1\pm0.7}{10}{22.1} & \BudgetCell{160.1\pm1.0}{20}{43.0} & \BudgetCell{167.1\pm0.8}{40}{81.9} & \BudgetCell{65.0\pm1.6}{10}{23.2} & \BudgetCell{74.1\pm0.8}{20}{45.1} & \BudgetCell{76.7\pm2.9}{40}{88.2} \\
\bottomrule
\end{tabular*}
\endgroup
\end{table*}

\begin{table*}[t]
\centering
\caption{Absolute whole-function value RMSE underlying the component-ablation
figure at $d=100$. Values are mean $\pm$ sample standard deviation. The
$\dagger$ entries summarize two independent inference replicates rather than
training seeds.}
\label{tab:component-ablation-raw}
\resizebox{\textwidth}{!}{%
\begin{tabular}{lcccccc}
\toprule
& & \multicolumn{3}{c}{MCV ablations} & & \\
\cmidrule(lr){3-5}
PDE & Full TA & w/o infer. & w/o train. & w/o all
& w/o terminal anchoring & w/o tangent updates$^{\dagger}$ \\
\midrule
Radial Log-Terminal HJB
& $\mathbf{8.68\mathrm{e}{-4} \pm 5.63\mathrm{e}{-5}}$
& $3.03\mathrm{e}{-3} \pm 4.75\mathrm{e}{-5}$
& $8.85\mathrm{e}{-4} \pm 5.20\mathrm{e}{-5}$
& $3.04\mathrm{e}{-3} \pm 5.58\mathrm{e}{-5}$
& $1.01\mathrm{e}{-3} \pm 9.35\mathrm{e}{-5}$
& $2.75\mathrm{e}{-3} \pm 3.35\mathrm{e}{-5}$ \\
Concave Cubic--Quadratic
& $\mathbf{3.42\mathrm{e}{-4} \pm 9.78\mathrm{e}{-6}}$
& $1.85\mathrm{e}{-3} \pm 1.48\mathrm{e}{-5}$
& $3.56\mathrm{e}{-4} \pm 9.59\mathrm{e}{-6}$
& $1.85\mathrm{e}{-3} \pm 1.51\mathrm{e}{-5}$
& $3.56\mathrm{e}{-4} \pm 1.10\mathrm{e}{-5}$
& $3.35\mathrm{e}{-3} \pm 2.38\mathrm{e}{-5}$ \\
Convex Cubic--Quadratic
& $\mathbf{2.23\mathrm{e}{-4} \pm 5.02\mathrm{e}{-6}}$
& $1.56\mathrm{e}{-3} \pm 7.53\mathrm{e}{-5}$
& $2.30\mathrm{e}{-4} \pm 5.24\mathrm{e}{-6}$
& $1.56\mathrm{e}{-3} \pm 7.41\mathrm{e}{-5}$
& $2.34\mathrm{e}{-4} \pm 7.93\mathrm{e}{-6}$
& $5.14\mathrm{e}{-3} \pm 1.64\mathrm{e}{-5}$ \\
Oscillatory Value--Gradient
& $\mathbf{8.58\mathrm{e}{-4} \pm 4.67\mathrm{e}{-5}}$
& $1.91\mathrm{e}{-3} \pm 5.21\mathrm{e}{-5}$
& $8.96\mathrm{e}{-4} \pm 3.70\mathrm{e}{-5}$
& $1.93\mathrm{e}{-3} \pm 4.86\mathrm{e}{-5}$
& $9.01\mathrm{e}{-4} \pm 7.22\mathrm{e}{-5}$
& $6.44\mathrm{e}{-3} \pm 1.56\mathrm{e}{-6}$ \\
\bottomrule
\end{tabular}%
}
\end{table*}

\begin{table*}[t]
\centering
\caption{Absolute whole-function value RMSE along the Tangent-Actor iteration
trajectory at $d=100$.  Values are mean $\pm$ sample standard deviation over
the three paired seed-indexed evaluations.}
\label{tab:tangent-update-raw}
\resizebox{\textwidth}{!}{%
\begin{tabular}{lccccc}
\toprule
& Initial tangent & \multicolumn{4}{c}{Learned tangent updates} \\
\cmidrule(lr){3-6}
PDE & $A_0$ & $A_1$ & $A_2$ & $A_3$ & $A_4$ \\
\midrule
Radial Log-Terminal HJB
& $2.717\mathrm{e}{-3} \pm 1.543\mathrm{e}{-5}$
& $1.539\mathrm{e}{-3} \pm 1.311\mathrm{e}{-4}$
& $1.093\mathrm{e}{-3} \pm 4.434\mathrm{e}{-5}$
& $9.822\mathrm{e}{-4} \pm 9.366\mathrm{e}{-5}$
& $\mathbf{8.677\mathrm{e}{-4} \pm 5.630\mathrm{e}{-5}}$ \\
Concave Cubic--Quadratic
& $3.340\mathrm{e}{-3} \pm 2.268\mathrm{e}{-5}$
& $3.633\mathrm{e}{-4} \pm 1.192\mathrm{e}{-5}$
& $3.463\mathrm{e}{-4} \pm 1.037\mathrm{e}{-5}$
& $3.423\mathrm{e}{-4} \pm 8.804\mathrm{e}{-6}$
& $\mathbf{3.417\mathrm{e}{-4} \pm 9.862\mathrm{e}{-6}}$ \\
Convex Cubic--Quadratic
& $5.147\mathrm{e}{-3} \pm 1.521\mathrm{e}{-5}$
& $2.387\mathrm{e}{-4} \pm 4.012\mathrm{e}{-6}$
& $2.262\mathrm{e}{-4} \pm 3.208\mathrm{e}{-6}$
& $2.240\mathrm{e}{-4} \pm 3.513\mathrm{e}{-6}$
& $\mathbf{2.232\mathrm{e}{-4} \pm 5.019\mathrm{e}{-6}}$ \\
Oscillatory Value--Gradient
& $6.424\mathrm{e}{-3} \pm 3.150\mathrm{e}{-5}$
& $1.642\mathrm{e}{-3} \pm 9.988\mathrm{e}{-5}$
& $9.878\mathrm{e}{-4} \pm 1.614\mathrm{e}{-4}$
& $8.848\mathrm{e}{-4} \pm 4.874\mathrm{e}{-5}$
& $\mathbf{8.579\mathrm{e}{-4} \pm 4.671\mathrm{e}{-5}}$ \\
\bottomrule
\end{tabular}%
}
\end{table*}

%% file: appendix/proofs.tex
% Appendix for Section 4: Statistical and Theoretical Foundations.
% Requires amsmath, amssymb, amsthm and the theorem/proposition environments
% already declared in the ICML main.tex.

\section{Proofs and Technical Assumptions}
\label{app:analysis_proofs}
\label{app:proofs}

This section proves the accuracy, exact-update, and variance claims
of Section~\ref{sec:theory}. Expectations for a trained actor are
conditional on that actor and use fresh evaluation paths.

\subsection{Setting and noise mechanism}
\label{app:setting}

Write $Y_w=(w,\sigma^\top\nabla w)$ for a smooth function $w$,
and $A=(r,q)$ for a fixed actor. The original PDE, its tangent,
and the frozen linear PDE are
\eqref{eq:problem}, \eqref{eq:tangent}, and
\eqref{eq:linear_pde}, respectively.

\noindent\textbf{(H1) Well-posedness.}
Assume the usual FK/MLP regularity and growth conditions
\citep{hutzenthaler2020gradient}, together with unique classical
solutions of the original and actor-frozen PDEs and finite
moments for the stochastic representations below.

\noindent\textbf{(H2) Driver regularity.}
On a common convex domain $\mathcal D$ containing the relevant
actor and solution value--gradient pairs, assume $f$ is $C^1$ in
$Y=(y,z)$ with $|f_y|\le L_y$. For second-order estimates, assume
$f$ is $C^2$ and $\|D_Y^2f\|_{\mathrm{op}}\le H$ along the
relevant segments.

\noindent\textbf{(H3) Pathwise differentiation.}
Only for gradient-label claims, assume the controlled stochastic
flow and corrected payoff are differentiable in the initial state
in $L^2$, with differentiation interchangeable with the
expectations, time integrals, and It\^o integrals used below.

\paragraph{Nonlinear Monte Carlo bias.}
\label{app:nonlinear_bias}

Consider a fixed state and a noisy gradient estimate
$\widehat z=z+b+\varepsilon$, where
$b=\mathbb E[\widehat z]-z$,
$\mathbb E[\varepsilon]=0$, and
$\Sigma=\operatorname{Cov}(\varepsilon)$.
Expanding the squared norm gives
\begin{equation}
\label{eq:app:jensen_general}
\mathbb E\|\widehat z\|^2-\|z\|^2
=2z^\top b+\|b\|^2+\operatorname{tr}(\Sigma).
\end{equation}
Thus, even when $\widehat z$ is unbiased ($b=0$),
a quadratic driver introduces a plug-in bias of
$\operatorname{tr}(\Sigma)$.
For an average of $M$ independent gradient estimates
with per-sample covariance $\Sigma_0$, this becomes
$\operatorname{tr}(\Sigma_0)/M$, scaling as $d/M$
when $m=d$ and coordinate variances are of
constant order. For the driver
$f(z)=-\frac12\|z\|^2$, the bias has the
corresponding negative sign and factor $1/2$.

\subsection{Actor consistency and exact updates}
\label{app:consistency}

Let $Y^A:=Y_{v^A}=(v^A,z_{v^A})$, and define the nonlinear
residual of the fixed-actor value by
\begin{equation}
\label{eq:app:residual}
\begin{aligned}
R_A
&=\partial_tv^A+\mathcal Lv^A+f(t,x,Y^A)\\
&=f(t,x,Y^A)-\mathcal T_A(t,x;Y^A).
\end{aligned}
\end{equation}
The second equality follows directly from the linear equation
\eqref{eq:linear_pde}.

\begin{proposition}[Second-order tangent consistency]
\label{prop:app:tangent_residual}
Under (H1)--(H2), let $\delta_A=Y^A-A$. Then
\begin{equation}
\label{eq:app:taylor_remainder}
\begin{aligned}
R_A(t,x)
=\int_0^1(1-\theta)\,
\delta_A^\top D_Y^2f(t,x,A+\theta\delta_A)
\delta_A\,d\theta,
\end{aligned}
\end{equation}
and consequently
\begin{equation}
\label{eq:app:residual_bound}
|R_A(t,x)|\le\frac H2\|Y^A(t,x)-A(t,x)\|^2.
\end{equation}
If $A=Y^A$ everywhere, then $v^A=u$.
\end{proposition}

\begin{proof}
Apply the second-order Taylor formula with integral remainder
to the function $Y\mapsto f(t,x,Y)$, expanding at $A$ and
evaluating at $Y^A=A+\delta_A$:
\[
\begin{aligned}
f(t,x,Y^A)
&=\mathcal T_A(t,x;Y^A)\\
&\quad+\int_0^1(1-\theta)
\delta_A^\top H_\theta\delta_A\,d\theta,
\end{aligned}
\]
where $H_\theta=D_Y^2f(t,x,A+\theta\delta_A)$.
The operator-norm bound on the Hessian and
$\int_0^1(1-\theta)\,d\theta=1/2$
give~\eqref{eq:app:residual_bound}.
At an exact actor fixed point, $\delta_A=0$, so
$R_A=0$. Equation~\eqref{eq:app:residual} and the shared
terminal condition show that $v^A$ solves the nonlinear PDE.
Uniqueness identifies it with $u$.
\end{proof}

The preceding estimate supports a reference-free consistency
criterion. For a distribution $\nu$ over training or validation
states, define
\[
\mathcal S_\nu(A)
=\mathbb E_{(t,x)\sim\nu}\|Y^A(t,x)-A(t,x)\|^2.
\]
Integrating~\eqref{eq:app:residual_bound} yields the useful
population relation
\begin{equation}
\label{eq:app:distribution_residual}
\mathbb E_\nu|R_A|\le\frac H2\mathcal S_\nu(A).
\end{equation}
It links actor self-consistency to the nonlinear residual on the
same state distribution.

To relate the residual to the error of the PDE solution, we use
a linear equation for the difference $v^A-u$.

\begin{proposition}[Residual-to-solution stability]
\label{prop:app:solution_stability}
Assume (H1)--(H2), including well-posedness of the diffusion
with the interpolated drift constructed below, and suppose
$R_A$ and $Y^A-A$ have finite sup norms. Then
\begin{equation}
\label{eq:app:solution_bound}
\begin{aligned}
\|v^A-u\|_\infty
&\le T e^{L_yT}\|R_A\|_\infty\\
&\le\frac{H T e^{L_yT}}2
\|Y^A-A\|_\infty^2.
\end{aligned}
\end{equation}
More precisely, the error is bounded by a weighted expectation
of $\|Y^A-A\|^2$ along a diffusion associated with the
interpolated gradient of $f$.
\end{proposition}

\begin{proof}
Set $w=v^A-u$ and introduce the segment
$Y_\theta=Y_u+\theta(Y^A-Y_u)$.
By the fundamental theorem of calculus,
\[
f(t,x,Y^A)-f(t,x,Y_u)
=\alpha(t,x)w+\beta(t,x)^\top z_w,
\]
where $z_w=\sigma^\top\nabla w$ and
\[
\begin{aligned}
\alpha(t,x)
&=\int_0^1f_y(t,x,Y_\theta)\,d\theta,\\
\beta(t,x)
&=\int_0^1\nabla_zf(t,x,Y_\theta)\,d\theta.
\end{aligned}
\]
Subtract the nonlinear equation for $u$ from the residual
equation for $v^A$ in~\eqref{eq:app:residual}:
\begin{equation}
\label{eq:app:error_linear_equation}
\partial_tw+\mathcal Lw
+\beta^\top z_w+\alpha w=R_A,
\qquad w(T,\cdot)=0.
\end{equation}
Let $X^\beta$ solve
\[
dX_s^\beta
=[\mu+\sigma\beta](s,X_s^\beta)\,ds
+\sigma(s,X_s^\beta)\,dW_s,
\qquad X_t^\beta=x,
\]
and let $D_s^\beta=
\exp(\int_t^s\alpha(\ell,X_\ell^\beta)\,d\ell)$.
Applying Feynman--Kac to~\eqref{eq:app:error_linear_equation}
gives
\begin{equation}
\label{eq:app:weighted_error}
w(t,x)
=-\mathbb E_{t,x}^\beta\int_t^T
D_s^\beta R_A(s,X_s^\beta)\,ds.
\end{equation}
Since $|\alpha|\le L_y$, the discount factor satisfies
$0<D_s^\beta\le e^{L_y(s-t)}$.
Using~\eqref{eq:app:residual_bound} under the expectation,
\[
|w(t,x)|\le\frac H2
\mathbb E_{t,x}^\beta\int_t^T
 e^{L_y(s-t)}\|Y^A-A\|^2(s,X_s^\beta)\,ds.
\]
Taking suprema yields~\eqref{eq:app:solution_bound}.
\end{proof}

The sup norm in~\eqref{eq:app:solution_bound} ranges over all
$(t,x)$, with Euclidean norm for value--gradient vectors; the
bound concerns the exact continuous-time solution $v^A$.
Finite validation states measure consistency only where sampled
and cannot certify this global norm, even though
\eqref{eq:app:distribution_residual} controls the average residual
on a chosen distribution. No convexity is needed for the bound.
It does not order direct value-head output against finite-step
FK--MCV estimates, which also incur the discretization and sampling
errors in~\eqref{eq:app:conditional_mse}.

\paragraph{Noise-corrected reference-free scores.}
Suppose $\widehat Y^A(t,x)$ is a stochastic value--gradient
label with conditional mean $Y^A(t,x)$ and conditional covariance
$\Sigma_A(t,x)$. For any fixed actor $A$,
\begin{equation}
\label{eq:app:consistency_noise}
\begin{aligned}
\mathbb E\bigl[\|\widehat Y^A-A\|^2\mid t,x,A\bigr]
={}&\|Y^A-A\|^2
+\operatorname{tr}\Sigma_A.
\end{aligned}
\end{equation}
Independent label replications therefore allow the variance term
to be estimated and subtracted, yielding an unbiased estimator of
the pointwise squared actor-consistency error for the specified
linear-evaluation target. For value and gradient terms with
different loss weights, the same identity holds in a weighted
Euclidean norm, with $\operatorname{tr}(W\Sigma_A)$ replacing
the covariance trace. Equation~\eqref{eq:app:distribution_residual}
then connects population consistency to the average residual.

\paragraph{Concave drivers and exact actor improvement.}
\label{app:concave_iteration}

Here assume additionally that $f(t,x,\cdot)$ is jointly concave
on $\mathcal D$, which contains $A$, $Y_u$, and all
$Y_{v^{A_j}}$ considered. Define the tangent gap
\begin{equation}
\label{eq:app:gap}
D_A(t,x;Y)=\mathcal T_A(t,x;Y)-f(t,x,Y)\ge0.
\end{equation}
We use $D_A(Y_w)(t,x)$ as shorthand for
$D_A(t,x;Y_w(t,x))$. This gap measures the difference between
a chosen tangent and the nonlinear driver at a given
value--gradient pair.

\begin{proposition}[Tangent-regret identity]
\label{prop:app:tangent_regret}
For any fixed actor $A$ satisfying (H1)--(H2),
\begin{equation}
\label{eq:app:regret_identity}
\begin{aligned}
v^A(t,x)-u(t,x)
&=\mathbb E_{t,x}^{A}\int_t^T C_s^A\\
&\quad D_A(Y_u)(s,X_s^A)\,ds.
\end{aligned}
\end{equation}
In particular, $v^A\ge u$ pointwise. If the Hessian
bound in (H2) holds along the
segment between $A$ and $Y_u$, then
\[
\begin{aligned}
0\le v^A(t,x)-u(t,x)
&\le\frac H2\mathbb E_{t,x}^A\int_t^T C_s^A\\
&\quad\|Y_u-A\|^2(s,X_s^A)\,ds.
\end{aligned}
\]
\end{proposition}

\begin{proof}
Write
$\mathcal L^A=\mathcal L+b_A^\top\sigma^\top\nabla$.
The true solution satisfies
\[
\begin{aligned}
\partial_tu+\mathcal L^Au+c_Au+h_A
&=-f(t,x,Y_u)+\mathcal T_A(t,x;Y_u)\\
&=D_A(t,x;Y_u).
\end{aligned}
\]
In contrast, $v^A$ solves
$\partial_tv^A+\mathcal L^Av^A+c_Av^A+h_A=0$.
Their difference $w=v^A-u$ consequently satisfies
\[
\partial_tw+\mathcal L^Aw+c_Aw=-D_A(t,x;Y_u),
\qquad w(T,\cdot)=0.
\]
Feynman--Kac yields~\eqref{eq:app:regret_identity}.
Concavity gives $D_A\ge0$, while the discount weight $C_s^A$
is strictly positive. The second-order tangent remainder
establishes the final bound.
\end{proof}

For $f(z)=-\tfrac12\|z\|^2$, take $A=q=a$. Its tangent
gap is exactly
$D_a(z)=\tfrac12\|a-z\|^2$, and $c_a=0$.
In the illustrative case $\mu=0$ and $\sigma=\sqrt2 I_d$,
\begin{equation}
\label{eq:app:quadratic_regret}
\begin{aligned}
v^a(t,x)-u(t,x)
&=\frac12\mathbb E^a_{t,x}\int_t^T\\
&\quad\|a-z_u\|^2(s,X_s^a)\,ds.
\end{aligned}
\end{equation}
where
$dX_s^a=-\sqrt2a(s,X_s^a)\,ds+\sqrt2\,dW_s$.

\begin{proposition}[Exact and verifiable actor improvement]
\label{prop:app:policy_improvement}
Let $v_j=v^{A_j}$ and $Y_j=(v_j,z_{v_j})$. For any next
actor $A_{j+1}$ for which the linear evaluation is well posed,
write $v_{j+1}=v^{A_{j+1}}$. Then
\begin{equation}
\label{eq:app:general_update_identity}
\begin{aligned}
v_j(t,x)-v_{j+1}(t,x)
&=\mathbb E_{t,x}^{A_{j+1}}\int_t^T\\
&\quad C_s^{A_{j+1}}\Delta_j(s,X_s^{A_{j+1}})\,ds,
\end{aligned}
\end{equation}
where
\[
\Delta_j(t,x)=\mathcal T_{A_j}(t,x;Y_j)
-\mathcal T_{A_{j+1}}(t,x;Y_j).
\]
For the exact tangent update $A_{j+1}=Y_j$,
$\Delta_j=D_{A_j}(Y_j)\ge0$, and hence
\begin{equation}
\label{eq:app:policy_order}
u(t,x)\le v_{j+1}(t,x)\le v_j(t,x).
\end{equation}
The same ordering holds for any update satisfying
$\Delta_j(t,x)\ge0$ throughout the domain.
\end{proposition}

\begin{proof}
The preceding actor $v_j$ satisfies
\[
\partial_tv_j+\mathcal Lv_j
+\mathcal T_{A_j}(t,x;Y_j)=0.
\]
Evaluate the new actor's affine driver at $Y_j$:
\[
\begin{aligned}
&\partial_tv_j+\mathcal Lv_j
+\mathcal T_{A_{j+1}}(t,x;Y_j)\\
&\qquad=-\left(
\mathcal T_{A_j}(t,x;Y_j)
-\mathcal T_{A_{j+1}}(t,x;Y_j)
\right)=-\Delta_j.
\end{aligned}
\]
Subtract the linear PDE for $v_{j+1}=v^{A_{j+1}}$.
The difference $w_j=v_j-v_{j+1}$ solves
\[
\partial_tw_j+\mathcal L^{A_{j+1}}w_j
+c_{A_{j+1}}w_j=-\Delta_j,
\qquad w_j(T,\cdot)=0.
\]
Applying Feynman--Kac gives
\eqref{eq:app:general_update_identity}.
For $A_{j+1}=Y_j$, the tangent identity
$\mathcal T_{Y_j}(Y_j)=f(Y_j)$ yields
$\Delta_j=D_{A_j}(Y_j)$. Its nonnegativity follows from
concavity. Finally, Proposition~\ref{prop:app:tangent_regret}
gives $v_{j+1}\ge u$ and establishes the ordering.
\end{proof}

\paragraph{Convex counterpart.}
For a jointly convex driver, the tangent inequality reverses:
$\mathcal T_A(Y)\le f(Y)$. The same two
Feynman--Kac identities then yield
$v^A\le u$ and, for the exact tangent update,
$v_j\le v_{j+1}\le u$. The corresponding result is obtained
by applying the arguments above to the gap
$f(Y)-\mathcal T_A(Y)\ge0$.

\subsection{Martingale correction and gradient labels}
\label{app:martingale_proofs}

For a fixed actor $A$, introduce the controlled diffusion
\[
\begin{aligned}
dX_s^A&=B_A(s,X_s^A)\,ds
+\sigma(s,X_s^A)\,dW_s,\\
X_t^A&=x,\qquad B_A=\mu+\sigma b_A.
\end{aligned}
\]
and the positive weight
$C_s^A=\exp(\int_t^s c_A(\ell,X_\ell^A)\,d\ell)$.
The linear Feynman--Kac payoff is
\[
P^A=C_T^Ag(X_T^A)
+\int_t^TC_s^Ah_A(s,X_s^A)\,ds.
\]

\begin{proposition}[Martingale representation and MCV variance]
\label{prop:app:mcv_variance}
Under (H1)--(H2), with the stated square-integrability
conditions,
\begin{equation}
\label{eq:app:ito_payoff}
P^A-v^A(t,x)
=\int_t^T C_s^A z_{v^A}(s,X_s^A)^\top\,dW_s.
\end{equation}
For any predictable, square-integrable gradient actor $q$,
let
\[
H_q^A=\int_t^TC_s^Aq(s,X_s^A)^\top\,dW_s,
\qquad\widetilde P^A=P^A-H_q^A.
\]
Then
\begin{equation}
\label{eq:app:mcv_unbiased}
\mathbb E_{t,x}[\widetilde P^A]=v^A(t,x)
\end{equation}
and
\begin{equation}
\label{eq:app:mcv_variance}
\begin{aligned}
\operatorname{Var}_{t,x}(\widetilde P^A)
&=\mathbb E_{t,x}^A\int_t^T(C_s^A)^2\\
&\quad\|z_{v^A}-q\|^2(s,X_s^A)\,ds.
\end{aligned}
\end{equation}
For the average of $M$ conditionally independent corrected
payoffs, the variance equals the right-hand side divided by $M$.
\end{proposition}

\begin{proof}
Apply It\^o's product rule to $C_s^Av^A(s,X_s^A)$
and substitute the frozen linear PDE:
\[
\begin{aligned}
d(C_s^Av^A(s,X_s^A))
&=-C_s^Ah_A(s,X_s^A)\,ds\\
&\quad+C_s^Az_{v^A}(s,X_s^A)^\top\,dW_s.
\end{aligned}
\]
Integrating from $t$ to $T$ and using $v^A(T,\cdot)=g$
gives~\eqref{eq:app:ito_payoff}.
Subtract the correction $H_q^A$ to obtain
\[
\widetilde P^A-v^A(t,x)
=\int_t^TC_s^A(z_{v^A}-q)(s,X_s^A)^\top\,dW_s.
\]
The It\^o integral has conditional mean zero, giving
\eqref{eq:app:mcv_unbiased}. Applying It\^o isometry yields
\eqref{eq:app:mcv_variance}; independence of the $M$ paths
gives the sample-mean variance formula.
\end{proof}

Equation~\eqref{eq:app:mcv_variance} measures the quality of the
control variate in a trajectory-weighted gradient norm. When
$q=z_{v^A}$ as a function along the controlled paths, the corrected
payoff is constant and both the continuous-time value variance and,
under (H3), its pathwise gradient variance vanish.

\begin{proposition}[Differentiation of corrected payoffs]
\label{prop:app:gradient_labels}
Assume (H3), and couple all initial states using the same
Brownian motion. At each fixed $(t,x)$,
\begin{equation}
\label{eq:app:gradient_label}
\mathbb E_{t,x}\bigl[\sigma(t,x)^\top
\nabla_x\widetilde P^A(t,x;W)\bigr]
=z_{v^A}(t,x).
\end{equation}
Moreover, put
\[
G_s(x)=C_s^{A,x}
\bigl(z_{v^A}-q\bigr)(s,X_s^{A,x})\in\mathbb R^m.
\]
Let $J_s^G(x)=\nabla_xG_s(x)\in\mathbb R^{m\times d}$.
For the single-path gradient estimator
$Z^A(t,x;W)=\sigma(t,x)^\top\nabla_x\widetilde P^A(t,x;W)$,
\begin{equation}
\label{eq:app:gradient_variance}
\begin{aligned}
&\mathbb E_{t,x}\|Z^A(t,x;W)-z_{v^A}(t,x)\|^2\\
&\quad=\mathbb E_{t,x}\int_t^T
\left\|\sigma(t,x)^\top[J_s^G(x)]^\top\right\|_F^2\,ds.
\end{aligned}
\end{equation}
Consequently, the corresponding $M$-path average has gradient
mean-squared error equal to the right-hand side divided by $M$.
\end{proposition}

\begin{proof}
By~\eqref{eq:app:mcv_unbiased}, the corrected payoff has
expectation $v^A(t,x)$ for each initial point $x$.
Assumption (H3) permits differentiation under the expectation:
\[
\begin{aligned}
\mathbb E[\sigma(t,x)^\top\nabla_x\widetilde P^A]
&=\sigma(t,x)^\top\nabla_x
\mathbb E[\widetilde P^A]\\
&=\sigma(t,x)^\top\nabla_xv^A=z_{v^A}(t,x).
\end{aligned}
\]
For the variance identity, write the corrected martingale
representation as
\[
\widetilde P^A(t,x;W)-v^A(t,x)
=\int_t^TG_s(x)^\top\,dW_s.
\]
Differentiating this identity in $L^2$ gives
\[
\nabla_x\widetilde P^A(t,x;W)-\nabla_xv^A(t,x)
=\int_t^T[J_s^G(x)]^\top\,dW_s.
\]
Multiply by the fixed matrix $\sigma(t,x)^\top$ and apply
the vector-valued It\^o isometry to obtain
\eqref{eq:app:gradient_variance}.
\end{proof}

For clarity about state dependence, set
$B_A=\mu+\sigma b_A$ and
$J_s=\partial X_s^{A,x}/\partial x$. Under the smoothness
conditions in (H3), $J_t=I_d$ and
\begin{equation}
\label{eq:app:sensitivity_sde}
\begin{aligned}
dJ_s={}&(\nabla_xB_A)(s,X_s^A)J_s\,ds\\
&+\sum_{k=1}^m(\nabla_x\sigma_{\cdot k})(s,X_s^A)
J_s\,dW_s^k.
\end{aligned}
\end{equation}
Thus both the forward drift and diffusion contribute to the
initial-state derivative. The state Jacobians of $c_A$, $h_A$,
and $q$ likewise appear when differentiating the weight, running
payoff, and martingale correction. Freezing network parameters
preserves all of these input--state derivatives.

\subsection{Finite-step evaluation and supervision}
\label{app:discretization}

Let $t=t_0<t_1<\cdots<t_N=T$, with increments
$\Delta t_n=t_{n+1}-t_n$ and
$\Delta W_n=W_{t_{n+1}}-W_{t_n}$. A left-endpoint Euler
approximation of the controlled diffusion and weight is
\begin{equation}
\label{eq:app:euler}
\begin{aligned}
X_{n+1}={}&X_n+B_A(t_n,X_n)\Delta t_n
+\sigma(t_n,X_n)\Delta W_n,\\
C_{n+1}={}&C_n\exp\bigl(c_A(t_n,X_n)\Delta t_n\bigr),
\qquad C_0=1.
\end{aligned}
\end{equation}
The resulting payoff and control variate are
\begin{equation}
\label{eq:app:euler_payoff}
\begin{aligned}
P_N^A={}&C_Ng(X_N)
+\sum_{n=0}^{N-1}C_nh_A(t_n,X_n)\Delta t_n,\\
H_{q,N}^A={}&\sum_{n=0}^{N-1}
C_nq(t_n,X_n)^\top\Delta W_n,\\
\widetilde P_N^A={}&P_N^A-H_{q,N}^A.
\end{aligned}
\end{equation}

\begin{proposition}[Finite-step centering and error decomposition]
\label{prop:app:discrete_mcv}
Fix $A$ and suppose the Euler payoffs have finite second moments.
Let $v_N^A(t,x)=\mathbb E[P_N^A\mid A]$. Then
\begin{equation}
\label{eq:app:discrete_centering}
\mathbb E[H_{q,N}^A\mid A]=0,
\qquad
\mathbb E[\widetilde P_N^A\mid A]=v_N^A(t,x).
\end{equation}
For $M$ conditionally independent discretized trajectories,
set $\widehat v_{M,N}^A=M^{-1}\sum_i\widetilde P_{N,i}^A$.
Then
\begin{equation}
\label{eq:app:conditional_mse}
\begin{aligned}
&\mathbb E\bigl[(\widehat v_{M,N}^A-u(t,x))^2\mid A\bigr]\\
&\quad=(v_N^A(t,x)-u(t,x))^2
+\frac1M\operatorname{Var}(\widetilde P_N^A\mid A).
\end{aligned}
\end{equation}
When the finite-step payoff is pathwise differentiable and
interchange is valid, the derivative of its corrected average is
unbiased for $\sigma(t,x)^\top\nabla_xv_N^A(t,x)$.
\end{proposition}

\begin{proof}
At every time step, $C_nq(t_n,X_n)$ is measurable with respect
to the information available at $t_n$, while
$\mathbb E[\Delta W_n\mid\mathcal F_{t_n}]=0$.
Thus
\[
\mathbb E[C_nq(t_n,X_n)^\top\Delta W_n\mid A]=0,
\]
and summing over $n$ gives~\eqref{eq:app:discrete_centering}.
The corrected sample mean has conditional expectation $v_N^A$
and conditional variance
$\operatorname{Var}(\widetilde P_N^A\mid A)/M$.
Expanding its squared error around $v_N^A$ gives
\eqref{eq:app:conditional_mse}, because the cross term has
zero conditional expectation.
Differentiating~\eqref{eq:app:discrete_centering} with respect
to $x$ under the stated conditions establishes the gradient claim.
\end{proof}

For antithetic simulation, the independent sampling units are
Brownian-path \emph{pairs}; the same decomposition applies to the
average of independent pair payoffs.
The first term in~\eqref{eq:app:conditional_mse} combines actor
linearization and time-discretization errors, while the second
measures finite-sample uncertainty. More independent paths
directly reduce the sampling term; time-step refinement targets
discretization error and can also change payoff variance.

Finally, consider the learning objective. For a fixed training
state and frozen source actor, let
$\widehat Y=Y^A+\epsilon$ with
$\mathbb E[\epsilon\mid t,x,A]=0$.
For any fixed candidate output $B_\theta(t,x)$ and any positive
semidefinite weight matrix $W$,
\begin{equation}
\label{eq:app:population_risk}
\begin{aligned}
&\mathbb E\bigl[
\|B_\theta-\widehat Y\|_W^2\mid t,x,A\bigr]\\
&\quad=\|B_\theta-Y^A\|_W^2
+\mathbb E\bigl[\|\epsilon\|_W^2\mid t,x,A\bigr],
\end{aligned}
\end{equation}
where $\|v\|_W^2=v^\top Wv$.
For discretized labels, replace $Y^A$ by the corresponding
finite-step value--gradient target. This identity shows that
conditionally centered stochastic supervision preserves the
population regression target, while variance reduction decreases
the additive noise component of the training risk.

\subsection{Newton-Type Refinement}
\label{app:newton_refinement}

Let $v_j=v^{A_j}$, $Y_j=(v_j,z_{v_j})$, and
$Y_u=(u,z_u)$. Define the nonlinear PDE operator
\[
\mathcal F(w)=\partial_t w+\mathcal Lw+f(t,x,Y_w),
\]
where $Y_w=(w,z_w)$. Its linearization is
\[
\begin{aligned}
D\mathcal F(w)[\eta]
={}&\partial_t\eta+\mathcal L\eta\\
&+\nabla_Y f(t,x,Y_w)^\top Y_\eta.
\end{aligned}
\]

\begin{proposition}[Local quadratic convergence]
\label{prop:newton_convergence}
Assume (H1)--(H2) and uniform stability of the
linearized PDE in the value--gradient norm:
\begin{equation}
\|Y_\eta\|_\infty
\le C_{\mathrm{lin}}
\|D\mathcal F(w)[\eta]\|_\infty,
\label{eq:newton_stability}
\end{equation}
for admissible $w$ in a neighborhood of $u$ and
perturbations satisfying $\eta(T,\cdot)=0$.
Then the exact actor update $A_{j+1}=Y_j$ satisfies
\[
e_{j+1}\le \frac{C_{\mathrm{lin}}H}{2}e_j^2,
\qquad e_j=\|Y_j-Y_u\|_\infty,
\]
and converges quadratically for sufficiently small $e_0$.
\end{proposition}

\begin{proof}
By the definition of the tangent, the updated linear
PDE is equivalent to
\[
\mathcal F(v_j)
+D\mathcal F(v_j)[v_{j+1}-v_j]=0.
\]
On the other hand, Taylor expansion around $v_j$ gives
\[
0=\mathcal F(u)
=\mathcal F(v_j)+D\mathcal F(v_j)[u-v_j]+R_j,
\]
where the second-order remainder satisfies
\[
\|R_j\|_\infty
\le \frac{H}{2}\|Y_j-Y_u\|_\infty^2.
\]
Subtracting the two equations yields
\[
D\mathcal F(v_j)[v_{j+1}-u]=R_j.
\]
Since $v_{j+1}$ and $u$ share the same terminal condition,
applying \eqref{eq:newton_stability} gives
\[
e_{j+1}
\le C_{\mathrm{lin}}\|R_j\|_\infty
\le \frac{C_{\mathrm{lin}}H}{2}e_j^2.
\]
For sufficiently small $e_0$, the iterates remain in
the stability neighborhood and converge quadratically.
\end{proof}

\section{Sensitivity to Increased Computational Budgets}
\label{app:budget_sensitivity}

\paragraph{Motivation and experimental design.}
In the original 100-dimensional \emph{Fourier--Tanh Coupled PDE} experiment,
Tangent-Actor, DPI, PINN--HTE, and SDGD-PINN require approximately
$22.6$, $10.6$, $4.8$, and $54.1$ minutes of training, respectively.
To test whether the lower budgets of DPI and PINN--HTE explain their accuracy
gaps, we study increased computation on two 100-dimensional problems: the
\emph{Full-Rank Log-Sum-Exp HJB} and the \emph{Fourier--Tanh Coupled PDE}.
Deep BSDE is examined separately as a query-wise solver; SDGD-PINN is not
scaled further in this study. For each method, one computational
hyperparameter is varied at a time, with all other training and model
settings fixed. Table~\ref{tab:baseline_budget_sensitivity} reports the
first three configurations in increasing parameter order from each frozen
sweep, not the configurations with the smallest test errors. All budget
sweeps use NVIDIA H100 GPUs and three independent training seeds. This budget-sensitivity experiment is separate from the 32-query single-point benchmark in Section~\ref{sec:exp_single_point}. Deep BSDE is evaluated on 64 frozen query states with three training seeds, requiring 192 independently trained models per configuration.

\paragraph{Budget axes.}
The three sweeps address distinct sources of computation.
\textbf{C0} increases nonlinear or optimization iterations: Picard rounds
for DPI, training epochs for PINN--HTE, and optimizer updates for Deep BSDE.
\textbf{C1} increases stochastic-estimation resources: integral Monte Carlo
samples for DPI, Hutchinson probes for PINN--HTE, and Brownian paths per
optimization step (batch size) for Deep BSDE.
\textbf{C2} increases epochs per Picard iteration for DPI, training batch size
for PINN--HTE, and Euler time-discretization steps for Deep BSDE. The last
choice also changes discretization error; C2 is therefore not a common
optimizer-budget axis across algorithms. C0 entries are genuine checkpoints
from continuous training trajectories; other nonidentical configurations
are trained separately. The common Deep BSDE reference configuration is
reused across sweeps where its numerical settings coincide.

\paragraph{Results and interpretation.}
Increasing C0 reduces Deep BSDE's mean RMSE from $0.1648$ to $0.1447$ on
the Full-Rank Log-Sum-Exp HJB and from $0.0767$ to $0.0595$ on the
Fourier--Tanh Coupled PDE, at cumulative 64-query training costs of
$85.8$ and $89.9$ minutes for the final settings, respectively. Increasing
the Deep BSDE batch size gives smaller improvements, while increasing its
Euler steps from 10 to 40 does not improve accuracy at the tested fixed
optimizer budget. DPI and PINN--HTE likewise display nonmonotone responses
to additional computation; for instance, increased Picard rounds improve
DPI on the Fourier--Tanh problem but not on the Full-Rank HJB over these
three displayed settings. The smallest observed errors remain well above the historical
Tangent-Actor reference RMSEs. For Deep BSDE,
this is a descriptive rather than paired comparison because its RMSE is
measured on a 64-state subset. Thus, the tested single-parameter increases
do not close the observed gap; these finite-budget observations cannot rule
out improvements from joint tuning, different schedules, or larger budgets.
No joint-scaling sweep is included.

\paragraph{Raw component-ablation results.}
The normalized effects in the component-ablation figure are computed from the
absolute whole-function value errors reported in
Table~\ref{tab:component-ablation-raw}.  Every entry uses the same frozen
960-state test bank, 64 Euler steps, and 1,024 Monte Carlo paths per state.
The three MCV columns form the crossed training--inference diagnostic: ``w/o
infer.'' uses an MCV-trained Actor with plain FK inference, ``w/o train.'' uses
a plain-label Actor with FK--MCV inference, and ``w/o all'' removes MCV from
both stages.  For every learned-Actor column, we report the mean and sample
standard deviation of the primary RMSE over training seeds $0,1,2$.  The
fixed-$A_0$ configuration has no fitted Actor and hence no training-seed
variability; its uncertainty instead summarizes two independent inference
replicates.  These absolute values make the scale of each normalized
degradation explicit.

\paragraph{Tangent-update trajectory.}
Table~\ref{tab:tangent-update-raw} reports the absolute RMSE after each of the
four learned tangent updates.  Here $A_0$ is the fixed terminal-based
initialization and $A_j$ is the Actor after update $j$.  Within each seed, all
five Actors are evaluated on the same frozen test bank and with common
Brownian random numbers.  The $A_0$ Actor is identical across seeds, so its
reported spread reflects inference-stream variability only; for
$A_1,\ldots,A_4$, it also includes training-seed variability.  This paired
iteration diagnostic uses its own evaluation streams, so its $A_0$ value can
differ slightly from the independently replicated ``w/o tangent updates''
entry in Table~\ref{tab:component-ablation-raw}.

\section{Benchmark PDEs and Reference Solutions}
\label{app:benchmark_pdes}

We describe the eight PDEs in
Table~\ref{tab:whole_function_8pde_complete}, including their
terminal conditions and reference solutions. Unless otherwise
specified, the spatial operator is $\Delta$, the diffusion
coefficient is $\sigma=\sqrt{2}I_d$, and
$z_u=\sqrt{2}\nabla_x u$. All problems are solved backward
from $t=T$. For the eight primary benchmarks, the dimensions are
$d\in\{20,50,100,200,400\}$. We additionally consider two
auxiliary $100$-dimensional benchmarks for the strong-baseline
and solution-field visualization studies; these are not included
in the aggregate eight-PDE tables.

\paragraph{Radial Log-Terminal HJB.}
We consider
\begin{equation}
\label{eq:bench_radial_hjb}
\begin{gathered}
 u_t+\Delta u-\|\nabla u\|^2=0, \qquad T=1,\\
 u(T,x)=\log\!\left(\frac{1+\|x\|^2}{2}\right).
\end{gathered}
\end{equation}
The Hopf--Cole transform gives the reference
\[
\begin{aligned}
 u(t,x)&=-\log\mathbb E\!\left[
 \frac{2}{1+\|X\|^2}\right],\\
 X&=x+\sqrt{2(T-t)}\,\xi,
 \quad\xi\sim\mathcal N(0,I_d).
\end{aligned}
\]
Rotational symmetry reduces its numerical evaluation to
one-dimensional quadrature.

\paragraph{OU--Gaussian Mixture HJB.}
This benchmark uses $\sigma=I_d$ and a linear drift:
\begin{equation}
\label{eq:bench_ou_gmm}
\begin{gathered}
 u_t+\tfrac12\Delta u+x^\top\nabla u
 -\tfrac12\|\nabla u\|^2-d=0,\\
 u(T,x)=-\log p_0(x),\qquad T=1.
\end{gathered}
\end{equation}
The terminal density $p_0$ is a frozen five-component
Gaussian mixture. Let $\{\pi_k,m_k\}_{k=1}^{5}$ be its
weights and means, with $\sum_k\pi_k=1$, and write
$\mathcal N_d(x;m,V)$ for the $d$-dimensional Gaussian
density. The exact reference is $u(t,x)=-\log p_{T-t}(x)$,
where
\begin{equation*}
\begin{aligned}
 p_\tau(x)&=\sum_{k=1}^5\pi_k\,
 \mathcal N_d(x;e^{-\tau}m_k,v_\tau I_d),\\
 v_\tau&=2e^{-2\tau}+\tfrac12(1-e^{-2\tau}).
\end{aligned}
\end{equation*}

\paragraph{Concave Cubic--Quadratic PDE.}
Let $b_1,b_2\in\mathbb R^d$ be fixed orthonormal vectors,
and define
\[
 g_{\rm trig}(x)=\tfrac12+
 0.15\bigl(\sin(b_1^\top x)+\sin(b_2^\top x)\bigr).
\]
We solve
\begin{equation}
\label{eq:bench_joint_concave}
\begin{gathered}
 u_t+\Delta u+u-u^3-\tfrac12\|z_u\|^2=0,\\
 u(T,x)=g_{\rm trig}(x),\qquad T=0.5.
\end{gathered}
\end{equation}
The driver is jointly concave in $(u,z_u)$ on the
relevant bounded value interval. An independent
periodic two-dimensional Fourier solver provides the
reference in coordinates $(b_1^\top x,b_2^\top x)$.

\paragraph{Convex Cubic--Quadratic PDE.}
With the same form of terminal condition, we reverse the
signs of the nonlinear terms:
\begin{equation}
\label{eq:bench_joint_convex}
\begin{gathered}
 u_t+\Delta u+u^3-u+\tfrac12\|z_u\|^2=0,\\
 u(T,x)=g_{\rm trig}(x),\qquad T=0.5.
\end{gathered}
\end{equation}
Its driver is jointly convex on the corresponding
bounded interval. We obtain the reference from an
independently refined two-dimensional spectral solve;
the implementation may equivalently use the change of
variables $w=-u$.

\paragraph{Oscillatory Value--Gradient PDE.}
This nonconvex--nonconcave example couples the solution
and its gradient:
\begin{equation}
\label{eq:bench_oscillatory}
\begin{aligned}
 u_t+\Delta u+0.2\sin(2\pi u)
 -\tfrac12\|z_u+u b_1\|^2&=0,\\
 u(T,x)&=g_{\rm osc}(x),
\end{aligned}
\end{equation}
where $T=0.5$ and
\[
 g_{\rm osc}(x)=\tfrac12+0.3
 \sin(b_1^\top x)\cos(b_2^\top x).
\]
The fixed orthonormal pair is specific to this PDE;
its reference is computed by an independently refined
two-dimensional Fourier solver.

\paragraph{Allen--Cahn.}
The value-only semilinear benchmark is
\begin{equation}
\label{eq:bench_allen_cahn}
\begin{gathered}
 u_t+\Delta u+u-u^3=0,\qquad T=0.3,\\
 u(T,x)=\frac{1}{2+0.4\|x\|^2}.
\end{gathered}
\end{equation}
By radial symmetry, $u(t,x)=U(t,s)$ with
$s=\|x\|^2$ solves
\[
 U_t+4sU_{ss}+2dU_s+U-U^3=0.
\]
We compute dimension-specific radial references using
spatial and temporal refinement and Richardson
extrapolation.

\paragraph{Full-Rank Log-Sum-Exp HJB.}
For the full-rank benchmark, let $K=2d$ and use
fixed vectors $b_1,\ldots,b_K\in\mathbb R^d$:
\begin{equation}
\label{eq:bench_fullrank_hjb}
\begin{gathered}
 u_t+\Delta u-\tfrac12\|z_u\|^2=0,\qquad T=0.25,\\
 u(T,x)=-\log\!\left(
 \frac1K\sum_{k=1}^K e^{b_k^\top x}\right).
\end{gathered}
\end{equation}
These $b_k$ are distinct from the two-direction bases
above. They are generated once and frozen, using
$b_k=\gamma v+\beta\lambda_k e_k$, where
$\|v\|=\|e_k\|=1$ and $\lambda_k\in[0.5,1.5]$.
The Hopf--Cole solution is available in closed form:
\begin{equation*}
\begin{aligned}
 u(t,x)=-\log\!\Bigg[\frac1K\sum_{k=1}^K
 \exp\!\bigl(&b_k^\top x\\[-2pt]
 &+(T-t)\|b_k\|^2\bigr)\Bigg].
\end{aligned}
\end{equation*}
The frozen dimension-specific $(\beta,\gamma)$ pairs
are $(1,1)$, $(1.5,1)$, $(1.5,1)$, $(2,1)$, and
$(2,1)$ for $d=20,50,100,200,400$, respectively.

\paragraph{Fourier--Tanh Coupled PDE.}
We consider
\begin{equation}
\label{eq:bench_fourier_tanh}
\begin{gathered}
 u_t+\Delta u+\tfrac12\tanh(u)\|z_u\|^2=0,\\
 u(T,x)=\operatorname{arsinh}(F_T(x)),\quad T=0.5,
\end{gathered}
\end{equation}
with $2d$ frozen dense Fourier directions $\omega_k$
of unit norm, signs $a_k\in\{-1,1\}$, and phases $\phi_k$.
Define
\[
 F_t(x)=\tfrac12+\frac{2}{\sqrt{2d}}
 \sum_{k=1}^{2d}a_k e^{-(T-t)}
 \sin(\omega_k^\top x+\phi_k).
\]
The substitution $F=\sinh(u)$ reduces the PDE to
the heat equation. Consequently,
$u(t,x)=\operatorname{arsinh}(F_t(x))$ is its
analytic reference.

\paragraph{Nonseparable Coupled PDE.}
As an additional $100$-dimensional strong-baseline benchmark,
let $B=[b_1,b_2]\in\mathbb R^{100\times 2}$ be a frozen
orthonormal basis and set $z_u=\sqrt{2}\nabla_xu$. We solve
\begin{equation}
\label{eq:bench_nonseparable}
\begin{gathered}
 u_t+\Delta u+u-u^3
 -\tfrac12\|z_u+u b_1\|^2=0,\qquad T=0.5,\\
 u(T,x)=\tfrac12
 +0.15\sin(b_1^\top x)
 +0.15\cos(b_2^\top x).
\end{gathered}
\end{equation}
The shifted quadratic term couples the value and gradient:
the driver cannot be written as the sum of a value-only term
and a gradient-only term, and its mixed derivative satisfies
$f_{uz}=-b_1$. Since the terminal condition and dynamics depend
on $x$ only through
$s=(b_1^\top x,b_2^\top x)$, an independently refined periodic
two-dimensional Fourier/Strang solver provides the numerical
reference. This spectral reference is not claimed to be exact.
The benchmark is used in the auxiliary pointwise strong-baseline
comparison and the solution-field visualization, rather than in
the primary eight-PDE aggregate tables.

\paragraph{Multimodal Fourier HJB.}
For the exploratory $100$-dimensional visualization benchmark,
let $B=[b_1,b_2]\in\mathbb R^{100\times2}$ be another frozen
orthonormal basis and write $s=B^\top x$. We consider
\begin{equation}
\label{eq:bench_multimodal_fourier_hjb}
\begin{gathered}
 u_t+\Delta u-\tfrac12\|z_u\|^2=0,
 \qquad T=0.25,\\
 u(T,x)=-\log\!\left[
 1+\sum_{j=1}^{6}a_j
 \cos\!\left(k_j^\top B^\top x+\phi_j\right)
 \right].
\end{gathered}
\end{equation}
The frozen Fourier parameters are
\begin{align*}
 (k_j)_{j=1}^{6}
 &=\bigl((1,0),(0,1),(1,1),(1,-1),(2,1),(1,-2)\bigr),\\
 (a_j)_{j=1}^{6}
 &=(0.18,0.16,0.14,0.12,0.08,0.07),\\
 (\phi_j)_{j=1}^{6}
 &=(0,0.70,-0.90,1.60,-1.20,2.20).
\end{align*}
Because $\sum_{j=1}^{6}|a_j|=0.75<1$, the logarithm's
argument is uniformly bounded below by $0.25$. The Hopf--Cole
transform yields the analytic solution
\begin{equation}
\label{eq:bench_multimodal_fourier_hjb_solution}
 u(t,x)=-\log\!\left[
 1+\sum_{j=1}^{6}a_j
 e^{-\|k_j\|^2(T-t)}
 \cos\!\left(k_j^\top B^\top x+\phi_j\right)
 \right].
\end{equation}
This benchmark was trained as an exploratory Tangent--Actor
problem using terminal-aware tangent learning. The analytic
solution was used only for post-training evaluation and was
not used as a nonterminal training label or for checkpoint
selection. It is not part of the primary eight-PDE suite.

\paragraph{Evaluation and reference usage.}
Test states are drawn from frozen, benchmark-specific
banks. The radial Log-Terminal HJB and the two-direction
coupled PDEs use Gaussian spatial states; the OU--GMM
states follow its source-specific time-dependent Gaussian
law; Allen--Cahn uses Brownian-marginal states; and the
Full-Rank and Fourier--Tanh benchmarks use uniform states
in $[-1,1]^d$. Analytic expressions and independently refined
numerical references are used for evaluation and, where
predeclared, benchmark calibration, but never as
nonterminal actor-supervision labels or for checkpoint
selection. All learned methods receive the full ambient
state $x$; known low-dimensional structure is used only
by independent reference computations.

%% file: appendix/graph.tex
\begin{figure*}[t]
    \centering
    \includegraphics[width=\textwidth]{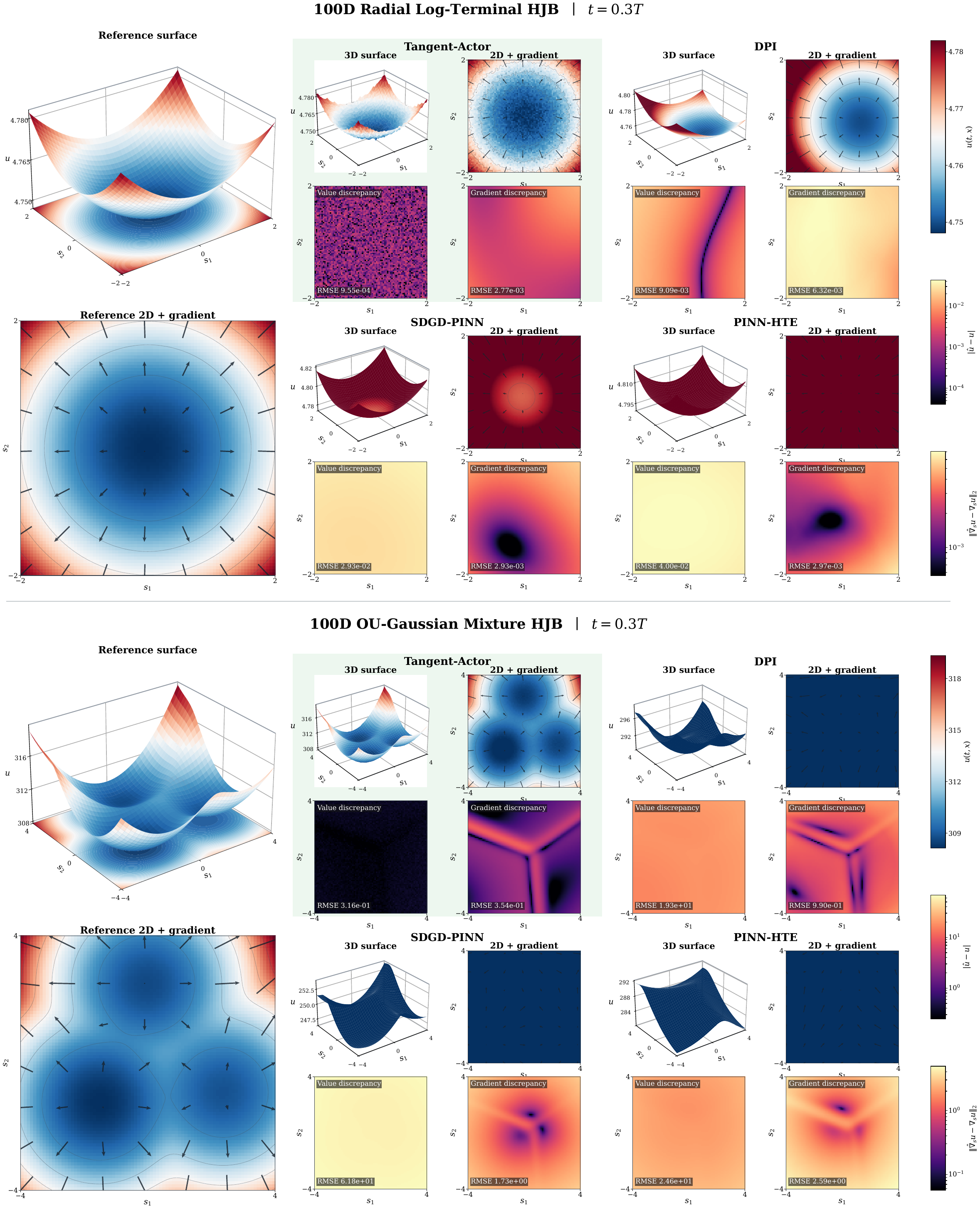}
    \caption{
    \textbf{Solution landscapes and errors on four
    high-dimensional PDEs.}    }
    \label{fig:appendix_solution_landscapes_1}
\end{figure*}
\begin{figure*}[t]
    \centering
    \includegraphics[width=\textwidth]{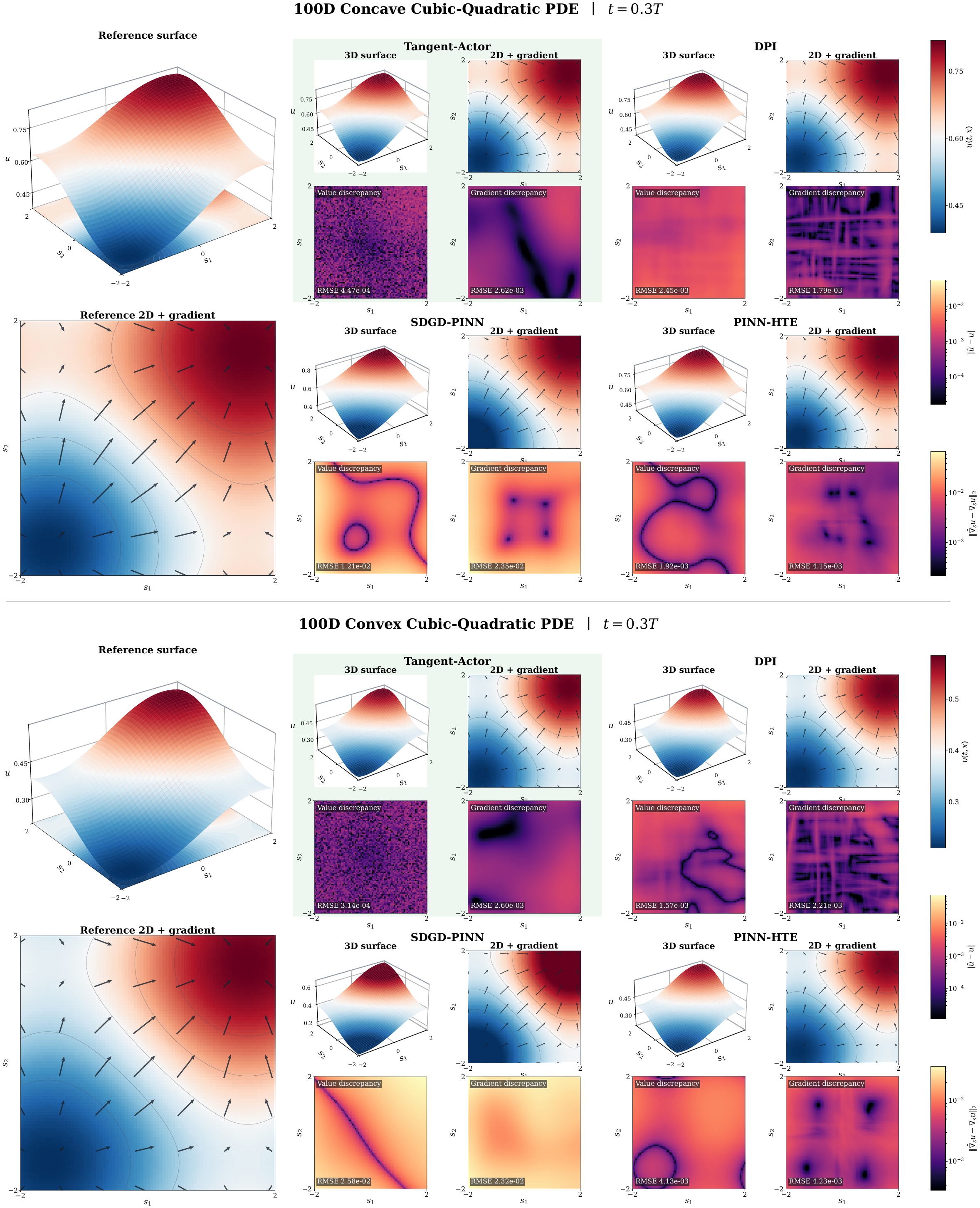}
    \caption{
    \textbf{Solution landscapes and errors on four
    high-dimensional PDEs.}  }
    \label{fig:appendix_solution_landscapes_2}
\end{figure*}
\begin{figure*}[t]
    \centering
    \includegraphics[width=\textwidth]{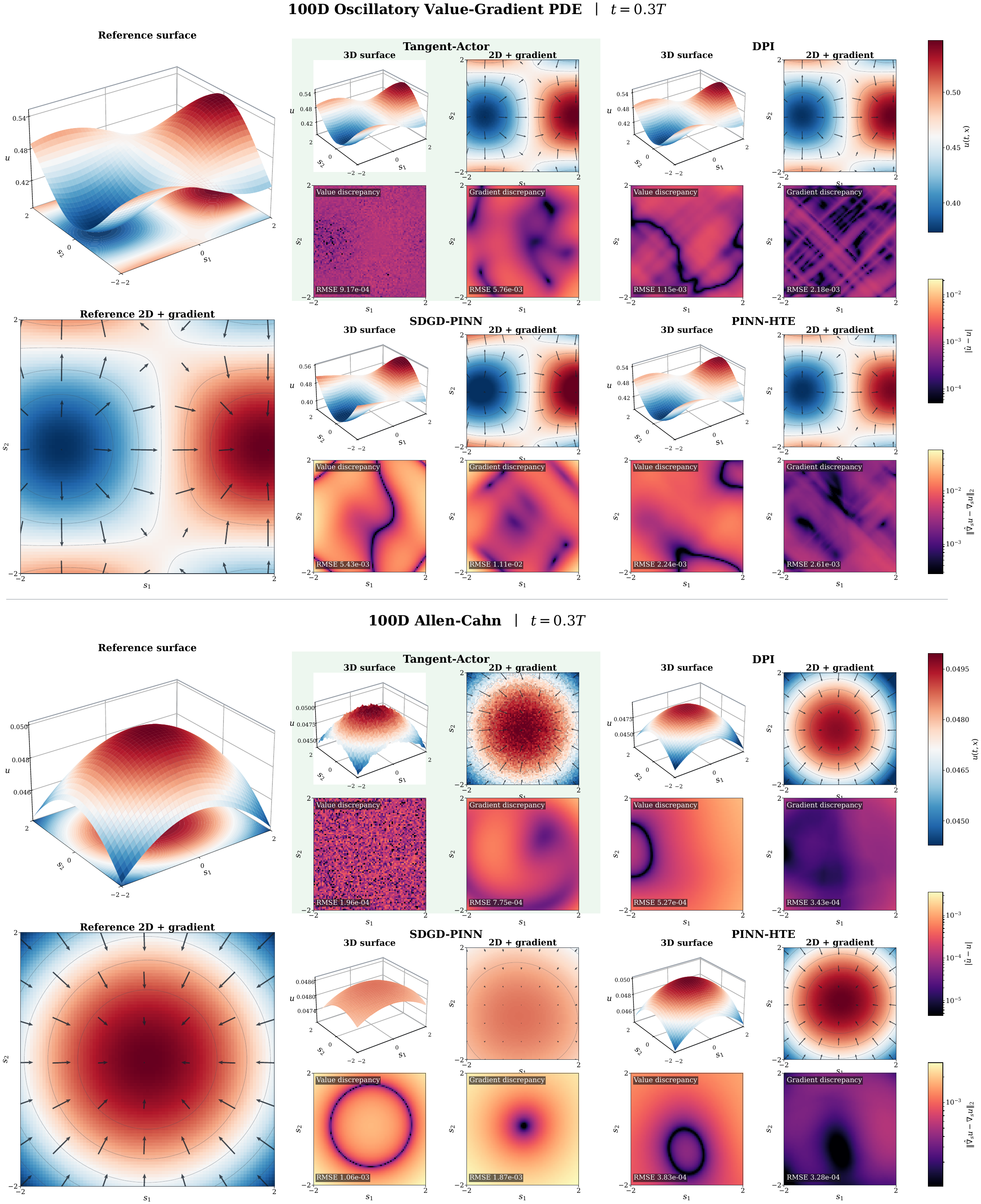}
    \caption{
    \textbf{Solution landscapes and errors on four
    high-dimensional PDEs.}}
    \label{fig:appendix_solution_landscapes_3}
\end{figure*}
\begin{figure*}[t]
    \centering
    \includegraphics[width=\textwidth]{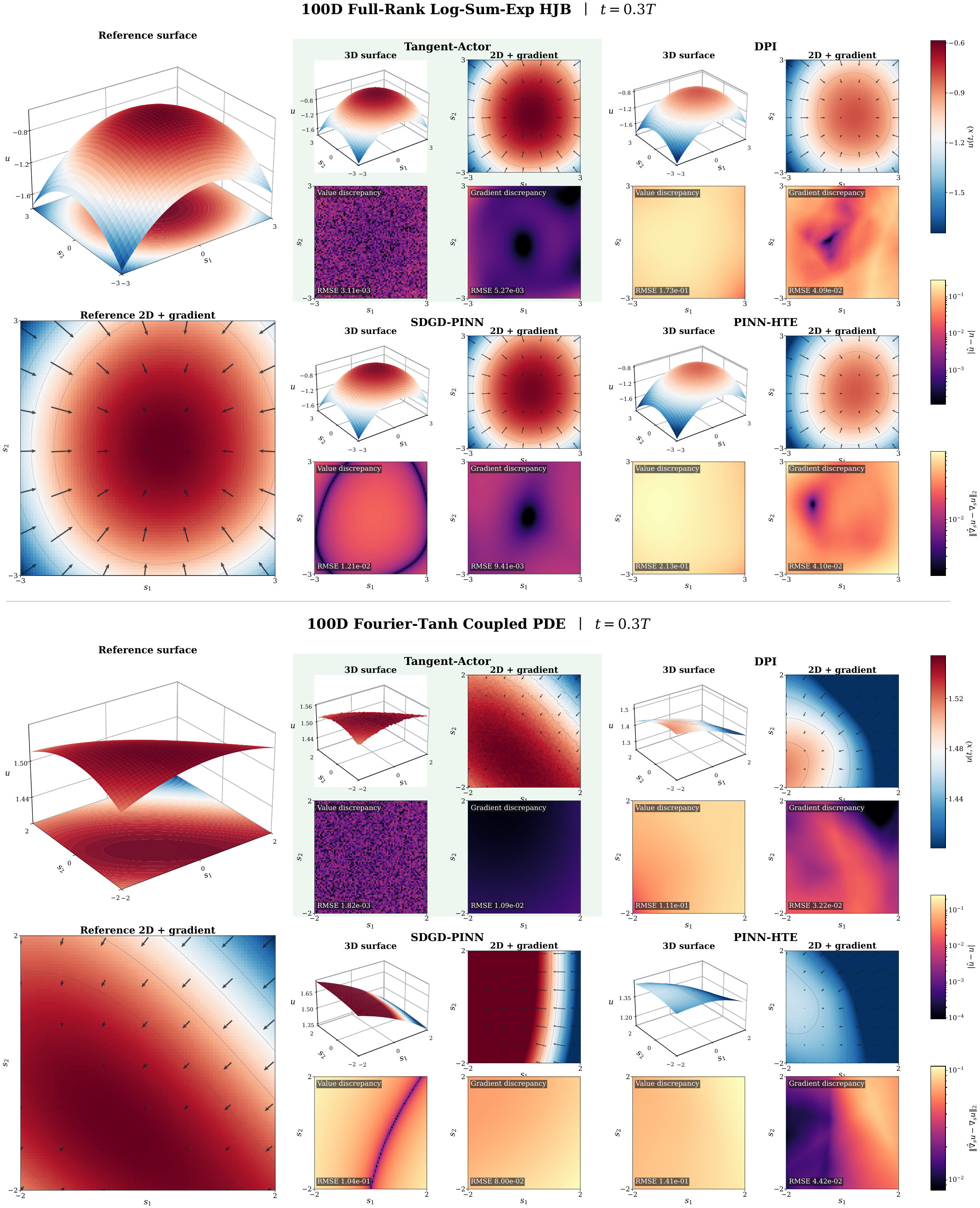}
    \caption{
    \textbf{Solution landscapes and errors on four
    high-dimensional PDEs.}}
    \label{fig:appendix_solution_landscapes_4}
\end{figure*}

%% file: appendix/experimental_configurations.tex
\section{Experimental Configurations and Reproducibility}
\label{app:experimental_configuration}

\paragraph{Protocol and provenance.}
All random input banks, seed namespaces, method budgets, and selection rules were frozen before test references were opened. Tangent--Actor checkpoints were selected using held-out stochastic tangent-label or fixed-point criteria, never the reported RMSE; analytic or independently refined spectral/radial references were used only for evaluation. Interrupted jobs restored the model, optimizer, scheduler, completed-step counter, and Python, NumPy, CPU, and CUDA RNG states. Every released bank, checkpoint, prediction file, and manifest is bound by SHA-256.

\paragraph{Software and hardware.}
The PACE ICE environment used Python 3.11.9, PyTorch 2.11.0+cu130 (CUDA 13.0), NumPy 2.4.6, SciPy 1.17.1, and Lightning 2.5.0.post0; the DeltaAI GH200 runs used Linux/aarch64, Python 3.12.9, NumPy 2.4.6, pandas 3.0.1, and Matplotlib 3.10.8. Baselines were pinned to upstream commits \texttt{e8616c2f531c} (DPI/PINN-HTE), \texttt{c597cc4fe9ca} (SDGD-PINN), and \texttt{e76fed80b199} (Deep BSDE); the full hashes are stored in the released manifests. Wall-clock comparisons use a single GPU type within each comparison; results produced on different GPU generations are compared only by accuracy, not by elapsed time.

Tables~\ref{tab:all_experiment_configs} and~\ref{tab:additional_experiment_configs} summarize the configurations. For TA experiments using antithetic sampling, a path count denotes individual trajectories (half as many antithetic pairs). ``TA'' denotes Tangent--Actor and ``MCV'' its martingale-control-variate Feynman--Kac estimator. Unless a row explicitly states otherwise, references are used only after training and reference-free checkpoint selection.

\begin{table*}[t]
\centering
\caption{Configurations for the primary accuracy comparisons and compute sweeps.}
\label{tab:all_experiment_configs}
\fontsize{7.0}{7.8}\selectfont
\setlength{\tabcolsep}{2.0pt}
\renewcommand{\arraystretch}{1.04}
\begin{tabularx}{\textwidth}{@{}
  >{\raggedright\arraybackslash}p{0.125\textwidth}
  >{\raggedright\arraybackslash}p{0.175\textwidth}
  >{\raggedright\arraybackslash}X
  >{\raggedright\arraybackslash}p{0.205\textwidth}
  >{\raggedright\arraybackslash}p{0.145\textwidth}@{}}
\toprule
\textbf{Experiment} & \textbf{PDEs and dimensions} & \textbf{Training/solver configuration} & \textbf{Evaluation and repetitions} & \textbf{Hardware} \\
\midrule

Main whole-function benchmark
& Eight PDEs: Radial Log-Terminal HJB, OU--Gaussian Mixture HJB, Concave and Convex Cubic--Quadratic, Oscillatory Value--Gradient, Allen--Cahn, Full-Rank Log-Sum-Exp HJB, and Fourier--Tanh Coupled; $d\in\{20,50,100,200,400\}$.
& TA: 8,192 training and 512 validation states; 128 paths and 32 time steps per label; four hidden layers of width 384 with SiLU; Adam, $1.5\times10^{-4}$ learning rate, batch 512, gradient clipping at 10; 5,000 fitting steps per update and four learned updates.  The checkpoint in $a_0,\ldots,a_4$ is selected by the held-out tangent/fixed-point score.  Baselines: DPI uses $4\times128$ ELU, 4,096 states/paths, 16 epochs per Picard round and $K=80$ (the native OU/GMM profile uses PISGradNet and $K=40$); PINN-HTE uses $4\times128$ ELU, HTE-16, terminal weight 10 and 30,000 epochs (native OU/GMM: PISGradNet, 20,000 epochs); SDGD-PINN uses $3\times1024$ tanh, learning rate $10^{-3}$ and 10,000 epochs with the source HJB or semilinear profile.
& Three independent training seeds (0, 1, 2) per method/cell and a common frozen bank of 960 states per PDE/dimension.  Primary TA values use 1,024-path, 64-step FK--MCV inference per seed; the second inference replicate is retained separately for diagnostics, not averaged into the primary result.  Post-freeze actor-iteration, plain-FK/MCV, Euler-step and path-count diagnostics reuse the selected checkpoints.
& Legacy six-PDE block: one NVIDIA GH200 120\,GB (DeltaAI).  Full-Rank and Fourier--Tanh expansion: one NVIDIA H100 80\,GB (PACE ICE), 8 CPU cores and 96\,GB RAM per Slurm task. \\
\addlinespace

Single-point comparison and direct-head audit
& Allen--Cahn, Full-Rank Log-Sum-Exp HJB, Fourier--Tanh Coupled PDE, and Joint Nonseparable; $d\in\{20,50,100,200,400\}$, 32 frozen $t=0$ queries per cell.
& TA uses the main configuration and one global model per PDE/dimension.  FH-MLP is the unprojected float64 recursion with $(n,M)=(3,16)$.  Deep BSDE trains a fresh model at every query: 20 Euler intervals, trainable scalar $Y_0$ and free $Z_0$, 19 nonshared $Z$ networks, two hidden layers of width $d+10$, batch normalization, batch 64 and validation batch 256; 2,000 Adam iterations at $10^{-2}$ (Allen--Cahn: 4,000 at $5\times10^{-4}$).
& TA: seed 0 and four independent 1,024-path/64-step inference replicates.  FH-MLP: ten independent estimates.  Deep BSDE: seeds 0, 1 and 2 for every query.  The direct-head diagnostic only extracts the selected seed-0 \texttt{actor\_r} arrays; it performs no new training or rollout.
& One NVIDIA H100 80\,GB per allocation on PACE ICE; 8 CPU cores and 96\,GB RAM.  Direct-head extraction and aggregation are CPU-only. \\
\addlinespace

Three-seed accuracy--compute sweeps
& 100D Full-Rank Log-Sum-Exp HJB and 100D Fourier--Tanh Coupled PDE; TA, DPI and PINN-HTE.
& One factor is varied at a time on a frozen, PDE-specific grid: TA varies actor-update count, paths per label, or fitting steps; DPI varies Picard rounds, MC samples, or epochs per round; PINN-HTE varies epochs, HTE probes, or batch size.  The center point is the corresponding frozen main configuration; checkpoints along a trajectory are reused only for that trajectory.
& Three independently trained seeds (0, 1, 2) per point; 168/168 formal runs and 76 aggregated curve points.  Curves report the mean and sample standard deviation of per-seed RMSEs; predictions are never ensembled.
& NVIDIA H100 80\,GB on PACE ICE; 69.424 allocated GPU-hours including calibration, failures and unchanged retries. \\
\addlinespace

Deep-BSDE budget audit
& The same two 100D PDEs; 64 frozen queries per PDE.
& Starting from the single-point Deep-BSDE configuration, the three frozen one-factor sweeps are optimizer updates $\{1000,2000,4000\}$, batch size $\{32,64,128\}$, and Euler intervals $\{10,20,40\}$.  A fresh scalar-initial-value model is trained for every query.
& Three seeds per setting; 30 tasks and 1,920 terminal records.  The common $2000/64/20$ checkpoint is byte-identically reused at the centers of the three sweeps.
& NVIDIA H100 80\,GB on PACE ICE; 30.34 allocated GPU-hours including recorded failures and retries. \\

\bottomrule
\end{tabularx}
\end{table*}

\begin{table*}[t]
\centering
\caption{Configurations for robustness, mechanism, amortization, and visualization audits.}
\label{tab:additional_experiment_configs}
\fontsize{7.0}{7.8}\selectfont
\setlength{\tabcolsep}{2.0pt}
\renewcommand{\arraystretch}{1.04}
\begin{tabularx}{\textwidth}{@{}
  >{\raggedright\arraybackslash}p{0.125\textwidth}
  >{\raggedright\arraybackslash}p{0.175\textwidth}
  >{\raggedright\arraybackslash}X
  >{\raggedright\arraybackslash}p{0.205\textwidth}
  >{\raggedright\arraybackslash}p{0.145\textwidth}@{}}
\toprule
\textbf{Experiment} & \textbf{PDEs and dimensions} & \textbf{Training/solver configuration} & \textbf{Evaluation and repetitions} & \textbf{Hardware} \\
\midrule

Hutzenthaler--Nguyen dimension-scaling example
& Effectively one-dimensional nonsmooth benchmark; $d\in\{50,100,200,400\}$.
& TA: full ambient input, three hidden layers of width 192, 32,768 occupation-measure training states and 2,048 validation states, 128 paths/label, 16 label steps, AdamW at $2\times10^{-4}$ with weight decay 1, at most 20,000 steps, checkpoint period 100 and patience 30.  FH-MLP uses its native float64 $n=M=3$ recursion.
& Confirmatory TA seeds 10, 11 and 12; reference-free checkpoint selection.  Each actor is evaluated with 128 paths, 16 steps and 256 independent repetitions (768 per dimension).  FH-MLP has 512 independent raw recursions per dimension; uncertainty uses 5,000 hierarchical-bootstrap draws.
& Local NVIDIA GeForce RTX 5070 Ti (16\,GB). \\
\addlinespace

High-budget FH-MLP robustness check
& The same Hutzenthaler--Nguyen PDE; $d=20,50,100,200,400,1000$.
& Five float64 full-history configurations: $(n,M)\in\{(3,8),(3,16),(3,24),(4,8),(5,8)\}$; no TA curve is included in this diagnostic.
& 512 independent raw recursions per configuration/dimension; seed 20261031; 4,000 bootstrap draws for the plotted 95\% intervals.
& Local NVIDIA GeForce RTX 5070 Ti (16\,GB), PyTorch 2.11.0+cu128. \\
\addlinespace

Bias--variance and MC-budget mechanism
& 100D Quadratic Gradient PDE and 100D Oscillatory Value--Gradient PDE.
& No retraining.  Frozen reference-free TA checkpoints (seed-0 $a_4$ and $a_2$) are evaluated with paired plain FK and FK--MCV paths.  The primary TA budget is 1,024 antithetic paths and 64 Euler steps; path sweep $\{64,128,256,512,1024\}$.  FH-MLP uses float64 $(n,M)=(3,16)$; $M\in\{4,8,12,16,24,32\}$ in its budget sweep.
& 64 newly frozen states per PDE and 100 independent stochastic repetitions per budget cell.  Plain FK and FK--MCV share paths, so their variance comparison is paired.
& Local NVIDIA GeForce RTX 5070 Ti; 1.564 measured GPU-hours. \\
\addlinespace

High-accuracy amortization break-even
& 100D Joint Nonseparable PDE; common RMSE targets 0.01 (primary) and 0.005 (secondary).
& Three frozen TA seeds; direct-head and FK--MCV (32, 128, 512 paths) are kept distinct.  FH-MLP candidates are $n=2$, $M\in\{32,48,64,96,128,192,256,384,512\}$ and $n=3$, $M\in\{24,32,48,64,96\}$.  Calibration selected direct TA, 32-path FK--MCV, and FH-MLP $(2,128)$ for the primary target.
& Fresh 64-query calibration and 128-query final banks; five FH replicates in each accuracy stage.  Three synchronized timing replicates execute common query prefixes up to $2^{20}$; TA training and selection time is charged even when checkpoints are reused.
& NVIDIA H100 80\,GB only on PACE ICE; 3.564 allocated GPU-hours for the new audit. \\
\addlinespace

Whole-field and visual-complexity figures
& Frozen two-dimensional slices of the eight main PDEs at $t/T=0.3$ (100D unless the caption specifies the 400D concave case), plus the 100D Nonseparable Coupled PDE and exploratory 100D Multimodal Fourier HJB at $t=0$.
& Fixed basis and orthogonal-complement vector; no smoothing or truth-based checkpoint choice.  Main-suite plots reuse frozen method checkpoints.  The exploratory multimodal actor uses 2,048/256 train/validation states, three updates, 128 paths and 16 steps per label, a $3\times192$ network and 2,500 fitting steps/update.
& One seed (0), an $81\times81$ displayed grid, and identical coordinates for every method within a PDE.  The additional complex-field figures use 512-path/32-step FK--MCV values; arrows use the separately learned projected actor gradient.  These are slice diagnostics, not full-distribution test errors.
& Checkpoint evaluation for the additional complex fields used two NVIDIA L40S GPUs on PACE ICE; the main-suite arrays inherit their audited GH200/H100 checkpoint provenance.  Matplotlib rendering is CPU-only and is not included in timing comparisons. \\

\bottomrule
\end{tabularx}
\end{table*}

%% file: references.bib
@misc{hutzenthaler2025curse,
  title={Full history recursive multilevel Picard approximations
         suffer from the curse of dimensionality for the
         Hamilton-Jacobi-Bellman equation of a stochastic
         control problem},
  author={Hutzenthaler, Martin and Nguyen, Tuan Anh},
  year={2025},
  eprint={2506.23969},
  archivePrefix={arXiv}
}

@book{fleming2006controlled,
  title={Controlled Markov Processes and Viscosity Solutions},
  author={Fleming, Wendell H. and Soner, H. Mete},
  year={2006},
  edition={2},
  publisher={Springer},
  doi={10.1007/0-387-31071-1}
}

@book{pham2009continuous,
  title={Continuous-time Stochastic Control and Optimization
         with Financial Applications},
  author={Pham, Huy{\^e}n},
  year={2009},
  publisher={Springer},
  doi={10.1007/978-3-540-89500-8}
}

@book{leveque2007finite,
  title={Finite Difference Methods for Ordinary and
         Partial Differential Equations:
         Steady-State and Time-Dependent Problems},
  author={LeVeque, Randall J.},
  year={2007},
  publisher={SIAM},
  doi={10.1137/1.9780898717839}
}

@article{e2021multilevel,
  title={Multilevel Picard Iterations for Solving Smooth
         Semilinear Parabolic Heat Equations},
  author={E, Weinan and Hutzenthaler, Martin and
          Jentzen, Arnulf and Kruse, Thomas},
  journal={Partial Differential Equations and Applications},
  volume={2},
  number={6},
  pages={80},
  year={2021},
  doi={10.1007/s42985-021-00089-5}
}

@article{han2026dpi,
  title={Deep Picard Iteration for High-Dimensional
         Nonlinear PDEs},
  author={Han, Jiequn and Hu, Wei and
          Long, Jihao and Zhao, Yue},
  journal={SIAM Journal on Scientific Computing},
  volume={48},
  number={1},
  pages={C1--C24},
  year={2026},
  doi={10.1137/24M169312X}
}

@article{han2018deepbsde,
  title={Solving High-Dimensional Partial Differential
         Equations Using Deep Learning},
  author={Han, Jiequn and Jentzen, Arnulf and E, Weinan},
  journal={Proceedings of the National Academy of Sciences},
  volume={115},
  number={34},
  pages={8505--8510},
  year={2018},
  doi={10.1073/pnas.1718942115}
}

@article{hure2020deepbackward,
  title={Deep Backward Schemes for High-Dimensional
         Nonlinear PDEs},
  author={Hur{\'e}, C{\^o}me and Pham, Huy{\^e}n
          and Warin, Xavier},
  journal={Mathematics of Computation},
  volume={89},
  number={324},
  pages={1547--1579},
  year={2020},
  doi={10.1090/mcom/3514}
}

@article{beck2021splitting,
  title={Deep Splitting Method for Parabolic PDEs},
  author={Beck, Christian and Becker, Sebastian
          and Cheridito, Patrick and Jentzen, Arnulf
          and Neufeld, Ariel},
  journal={SIAM Journal on Scientific Computing},
  volume={43},
  number={5},
  pages={A3135--A3154},
  year={2021},
  doi={10.1137/19M1297919}
}

@article{raissi2019pinn,
  title={Physics-Informed Neural Networks:
         A Deep Learning Framework for Solving Forward
         and Inverse Problems Involving Nonlinear
         Partial Differential Equations},
  author={Raissi, Maziar and Perdikaris, Paris
          and Karniadakis, George Em},
  journal={Journal of Computational Physics},
  volume={378},
  pages={686--707},
  year={2019},
  doi={10.1016/j.jcp.2018.10.045}
}

@article{hu2024sdgd,
  title={Tackling the Curse of Dimensionality
         with Physics-Informed Neural Networks},
  author={Hu, Zheyuan and Shukla, Khemraj
          and Karniadakis, George Em and Kawaguchi, Kenji},
  journal={Neural Networks},
  volume={176},
  pages={106369},
  year={2024},
  doi={10.1016/j.neunet.2024.106369}
}

@article{bokanowski2009howard,
  title={Some Convergence Results for Howard's Algorithm},
  author={Bokanowski, Olivier and Maroso, Stefania
          and Zidani, Hasnaa},
  journal={SIAM Journal on Numerical Analysis},
  volume={47},
  number={4},
  pages={3001--3026},
  year={2009},
  doi={10.1137/08073041X}
}

@article{ito2021policy,
  title={A Neural Network-Based Policy Iteration Algorithm
         with Global {$H^2$}-Superlinear Convergence
         for Stochastic Games on Domains},
  author={Ito, Kazufumi and Reisinger, Christoph
          and Zhang, Yufei},
  journal={Foundations of Computational Mathematics},
  volume={21},
  pages={331--374},
  year={2021},
  doi={10.1007/s10208-020-09460-1}
}

@article{bensoussan2023valuegradient,
  title={Value-Gradient Based Formulation of Optimal Control
         Problem and Machine Learning Algorithm},
  author={Bensoussan, Alain and Han, Jiayue
          and Yam, Sheung Chi Phillip and Zhou, Xiang},
  journal={SIAM Journal on Numerical Analysis},
  volume={61},
  number={2},
  pages={973--994},
  year={2023},
  doi={10.1137/21M1442838}
}

@misc{cohen2025actorcritic,
  title={Neural Actor-Critic Methods for
         Hamilton-Jacobi-Bellman PDEs:
         Asymptotic Analysis and Numerical Studies},
  author={Cohen, Samuel N. and Hebner, Jackson
          and Jiang, Deqing and Sirignano, Justin},
  year={2025},
  eprint={2507.06428},
  archivePrefix={arXiv}
}

@article{sabate2022unbiased,
  title={Unbiased Deep Solvers for Linear Parametric PDEs},
  author={Sabate Vidales, Marc and
          {\v S}i{\v s}ka, David and Szpruch, Lukasz},
  journal={Applied Mathematical Finance},
  volume={28},
  number={4},
  pages={299--329},
  year={2022},
  doi={10.1080/1350486X.2022.2030773}
}

@inproceedings{richter2022robust,
  title={Robust SDE-Based Variational Formulations
         for Solving Linear PDEs via Deep Learning},
  author={Richter, Lorenz and Berner, Julius},
  booktitle={Proceedings of the 39th International
             Conference on Machine Learning},
  series={Proceedings of Machine Learning Research},
  volume={162},
  pages={18649--18666},
  year={2022},
  publisher={PMLR}
}

@incollection{eymard2000finite,
  title={Finite Volume Methods},
  author={Eymard, Robert and Gallou{\"e}t, Thierry
          and Herbin, Rapha{\`e}le},
  booktitle={Handbook of Numerical Analysis},
  volume={7},
  pages={713--1018},
  year={2000},
  publisher={Elsevier},
  doi={10.1016/S1570-8659(00)07005-8}
}

@book{brenner2008mathematical,
  title={The Mathematical Theory of Finite Element Methods},
  author={Brenner, Susanne C. and Scott, L. Ridgway},
  year={2008},
  edition={3},
  publisher={Springer},
  doi={10.1007/978-0-387-75934-0}
}

@article{hutzenthaler2020gradient,
  title={Multilevel Picard Approximations of High-Dimensional Semilinear Parabolic Differential Equations with Gradient-Dependent Nonlinearities},
  author={Hutzenthaler, Martin and Kruse, Thomas},
  journal={SIAM Journal on Numerical Analysis},
  year={2020}, doi={10.1137/17M1157015}
}

@misc{hutzenthaler2020mlp,
  title={Multilevel Picard Approximations for High-Dimensional Semilinear Second-Order PDEs with Lipschitz Nonlinearities},
  author={Hutzenthaler, Martin and Jentzen, Arnulf and Kruse, Thomas and Nguyen, Tuan Anh},
  year={2020}, eprint={2009.02484}, archivePrefix={arXiv},
  url={https://arxiv.org/abs/2009.02484}
}

@article{henrylabordere2019branching,
  title   = {Branching Diffusion Representation of Semilinear
             PDEs and Monte Carlo Approximation},
  author  = {Henry-Labord{\`e}re, Pierre and Oudjane, Nadia
             and Tan, Xiaolu and Touzi, Nizar and Warin, Xavier},
  journal = {Annales de l'Institut Henri Poincar{\'e},
             Probabilit{\'e}s et Statistiques},
  volume  = {55},
  number  = {1},
  pages   = {184--210},
  year    = {2019},
  doi     = {10.1214/17-AIHP880}
}

@article{rhee2015unbiased,
  title   = {Unbiased Estimation with Square Root Convergence
             for {SDE} Models},
  author  = {Rhee, Chang-Han and Glynn, Peter W.},
  journal = {Operations Research},
  volume  = {63},
  number  = {5},
  pages   = {1026--1043},
  year    = {2015},
  doi     = {10.1287/opre.2015.1404}
}

@inproceedings{blanchet2015unbiased,
  title     = {Unbiased Monte Carlo for Optimization and
               Functions of Expectations via Multi-Level
               Randomization},
  author    = {Blanchet, Jose H. and Glynn, Peter W.},
  booktitle = {Proceedings of the 2015 Winter Simulation
               Conference},
  pages     = {3656--3667},
  year      = {2015},
  publisher = {IEEE},
  doi       = {10.1109/WSC.2015.7408524}
}

@article{gobet2005regression,
  title   = {A Regression-Based Monte Carlo Method to Solve
             Backward Stochastic Differential Equations},
  author  = {Gobet, Emmanuel and Lemor, Jean-Philippe
             and Warin, Xavier},
  journal = {The Annals of Applied Probability},
  volume  = {15},
  number  = {3},
  pages   = {2172--2202},
  year    = {2005},
  doi     = {10.1214/105051605000000412}
}

@article{hu2024hte,
  title   = {Hutchinson Trace Estimation for High-Dimensional
             and High-Order Physics-Informed Neural Networks},
  author  = {Hu, Zheyuan and Shi, Zekun and
             Karniadakis, George Em and Kawaguchi, Kenji},
  journal = {Computer Methods in Applied Mechanics
             and Engineering},
  volume  = {424},
  pages   = {116883},
  year    = {2024},
  doi     = {10.1016/j.cma.2024.116883}
}

@article{germain2022approximation,
  title   = {Approximation error analysis of some deep backward schemes for nonlinear {PDE}s},
  author  = {Germain, Maximilien and Pham, Huy{\^e}n and Warin, Xavier},
  journal = {SIAM Journal on Scientific Computing},
  year    = {2022},
  note    = {arXiv:2006.01496}
}

@book{bellman1965quasilinearization,
  title     = {Quasilinearization and Nonlinear Boundary-Value
               Problems},
  author    = {Bellman, Richard E. and Kalaba, Robert E.},
  publisher = {American Elsevier Publishing Company},
  address   = {New York},
  year      = {1965}
}

@inproceedings{meng2024policy,
  title     = {Physics-Informed Neural Network Policy
               Iteration: Algorithms, Convergence, and
               Verification},
  author    = {Meng, Yiming and Zhou, Ruikun and
               Mukherjee, Amartya and Fitzsimmons, Maxwell
               and Song, Christopher and Liu, Jun},
  booktitle = {Proceedings of the 41st International Conference
               on Machine Learning},
  series    = {Proceedings of Machine Learning Research},
  volume    = {235},
  pages     = {35378--35403},
  publisher = {PMLR},
  year      = {2024},
  url       = {https://proceedings.mlr.press/v235/meng24b.html}
}
